\documentclass[aps,prx,twocolumn,longbibliography,nofootinbib,floatfix,amsmath,amssymb]{revtex4-2}
\usepackage[T1]{fontenc}
\usepackage{lmodern}
\usepackage{amsthm,mathtools,graphicx,xcolor,microtype}
\usepackage[colorlinks=true,allcolors=linkblue]{hyperref}
\definecolor{linkblue}{HTML}{244C84}
\hypersetup{pdftitle={Arithmetic protection in passive quantum sensing},pdfauthor={Wael Drif}}
\newtheorem{theorem}{Theorem}
\newtheorem{lemma}{Lemma}
\newcommand{\E}{\mathbb E}
\newcommand{\N}{\mathcal N}
\newcommand{\R}{\mathbb R}
\newcommand{\Z}{\mathbb Z}
\newcommand{\Q}{\mathbb Q}
\newcommand{\F}{F_n^*}
\newcommand{\ket}[1]{\lvert #1\rangle}
\newcommand{\bra}[1]{\langle #1\rvert}
\newcommand{\ip}[2]{\langle #1\mid #2\rangle}
\newcommand{\norm}[1]{\lVert #1\rVert}
\newcommand{\trans}{\mathsf T}
\newcommand{\diag}{\operatorname{diag}}
\newcommand{\Tr}{\operatorname{Tr}}
\newcommand{\Var}{\operatorname{Var}}
\newcommand{\ind}{\mathbf{1}}
\newcommand{\dd}{\mathrm{d}}
\newcommand{\ii}{\mathrm{i}}
\newcommand{\qid}{\mathbb I}
\newcommand{\cR}{\mathcal R}
\newcommand{\apref}[1]{Appendix~\ref{#1}}
\begin{document}

\title{Arithmetic protection in passive quantum sensing}
\author{Wael Drif}
\email{wael.drif@keio.jp}
\affiliation{Graduate School of Science and Technology, Keio University, 3-14-1 Hiyoshi, Kohoku, Yokohama, Kanagawa 223-8522, Japan}

\begin{abstract}
Entanglement can make arrays of quantum sensors far more precise, but noise can destroy this advantage. The advantage should survive if signal and noise vary along the array with different wavelengths, yet even then it can be lost. Here, we show that the outcome depends on the sensors themselves, namely on how strongly each of their internal states couples to the field. For sinusoidal signals and Gaussian noise of finite range, we derive the exact condition on these coupling strengths for the quantum Fisher information to grow as the square of the number of sensors. Otherwise the growth is only linear, for every entangled state and measurement. We show how to test this condition and to design sensors that meet it. Suppose, for example, that the signal repeats after five sensors and the noise contains every wavelength but this one. Evenly spaced coupling strengths then fail for the same reason that crystals have no fivefold symmetry. Three strengths with spacings in the golden ratio succeed, and we determine how precisely they must be tuned. Sensors can thus be protected from such noise by their coupling strengths alone, without control during the measurement.
\end{abstract}

\maketitle

\section{Introduction}\label{sec:intro}
Quantum sensors are increasingly used in arrays. Atoms in an optical lattice, ions in a trap or spins in a crystal sample a field at many places at once, which makes it possible to compare distant clocks \cite{komar}, to map weak fields \cite{degen} or to pick one wave out of several \cite{waves}. Entanglement can make such an array more than the sum of its parts. For $n$ independent sensors, the information about the strength of a field is proportional to $n$, whereas for an entangled state it can grow as $n^2$ \cite{giovannetti,pezze}. This advantage is fragile, because random fields that act on every sensor independently turn the quadratic growth back into a linear one, however weak they are \cite{huelga,elusive}.

\begin{figure*}[t]
\centering\includegraphics[width=\textwidth]{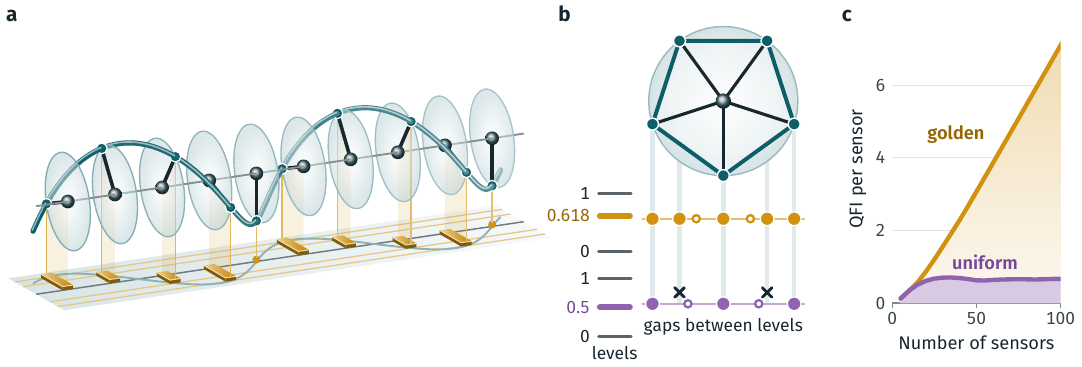}
\caption{Moving one level decides whether the advantage of entanglement grows with the array. The noise vanishes at the wavelength of the signal, which has five sites per period. (a)~To cancel this noise, each sensor (sphere) must contribute with a weight that is the shadow (gold bar on the floor) of a pointer that turns by $72^\circ$ from site to site. (b)~Seen along the array, the tips of the pointers are the corners of a regular pentagon. Their shadows have to coincide with gaps, the differences between two levels of the sensor. Filled dots: gaps that the pattern uses. Open dots: other gaps. Crosses: gaps that the pattern needs but the sensor does not have. The levels $0$, $0.618$ and $1$ (golden) provide all five shadows, the levels $0$, $0.5$ and $1$ (uniform) do not. (c)~Quantum Fisher information (QFI) per sensor if the array is divided into groups in the best way and each group is in a superposition of two product states (noise strength $\sigma=2$, Appendix~\ref{app:figures}).}\label{fig:idea}
\end{figure*}

In an array, however, noise is rarely independent. A fluctuating source usually reaches several sensors at once, so that the random fields at neighboring sites are related and some spatial components of the noise are weak or missing. This can rescue the quadratic growth \cite{jeske}, since the array can be prepared in a superposition that does not respond to the components that are present. This idea underlies decoherence-free subspaces \cite{lidar,roos}, their approximate versions \cite{hamann} and error correction that tells signal and noise apart by their spatial profiles \cite{layden}. In such a superposition, the field at every site counts with a certain weight, which can be positive, negative or zero. If every site could have any weight, the weights could follow a wave that is absent from the noise, and the array would sense a signal of this shape undisturbed.

Weights that can be chosen freely require control during the measurement. Flipping a spin in the middle of the exposure, for example, reverses its contribution for the rest of the time, and flips at other moments give every value in between \cite{sekatski}. Without such control, the coupling of every sensor to the field is fixed and can take only a few values, the levels of the sensor. A superposition responds to the field because its parts occupy different levels and therefore acquire different phases, so that the weight of a site is the difference between two levels \cite{sekatski}. A sensor with a few levels thus offers only a few weights. Where the ideal weights are not among them, rounding leaves a small part of the noise at every site, and these parts add up along the array.

Does this always end the quadratic growth in long arrays? A superposition of very many states might combine the available weights in ways that no pair of states can. General bounds on the precision \cite{escher,zhou} also exist for correlated noise \cite{mac,kurd}, for which optimized strategies have been compared \cite{ghosh}. These results limit what a given array can achieve, but they do not tell which property of the levels decides between quadratic and linear growth.

Here, we find this property for a sinusoidal signal and Gaussian noise of finite range. The quadratic growth survives if and only if there is a repeating pattern of weights, each of them a difference between two levels, for which the noise cancels and the signal adds up along the array. If no such pattern exists, the growth is linear for every entangled input and every measurement. The noise alone therefore does not decide whether the advantage of entanglement grows with the array. What decides is an arithmetic relation between the noise and the levels, and moving a single level can change the outcome (Fig.~\ref{fig:idea}). We turn this criterion into rules for the design of sensors, determine for the example of Fig.~\ref{fig:idea} how precisely sensor, noise and signal have to match, and show that an amplitude that is only known to lie in a fixed interval can be measured with the full gain.
\section{A fixed array weights the field by level differences}\label{sec:model}
\subsection{Array, signal and noise}
Consider $n$ identical sensors in a row, one at each site $i=1,\ldots,n$, which all couple to the field at their site through the same Hermitian operator $H$. The distinct eigenvalues of $H$, which we call the levels of the sensor, form a finite set $A\subset\R$ with the span $\Delta=\max A-\min A>0$. Each of them may be degenerate. The levels describe the coupling to the field and not the energy of the undisturbed sensor. If a spin couples through its component along one axis, for example, its levels are evenly spaced, whereas other positions are possible if the coupling contains further terms. For a particle with spin one, whose component $J_z$ has the eigenvalues $-1$, $0$ and $1$, the coupling $H=x\,\qid+J_z/2+(\frac12-x)J_z^2$ has the levels $0$, $x$ and $1$, where $\qid$ is the identity. The quadratic term has to be part of the coupling to the field, for the signal as well as for the noise. A quadratic shift of the energies alone is not sufficient.

The field at site $i$ is the sum $\theta f_i+\beta_i$ of a signal and of noise. The signal is a wave $f_i=\cos(ki+\varphi)$ whose wave number $0<k<\pi$ and phase $\varphi$ are known, whereas its amplitude $\theta$ is the quantity to be measured. A sensor in the level $h$ acquires a phase that is $h$ times the field, where the duration of the exposure is absorbed into $\theta$ and $\beta_i$. The array thus undergoes the operation
\begin{equation}\label{eq:port}
\begin{split}
 U_{\theta,\beta}&=\exp\!\left[-\ii\sum_{i=1}^n(\theta f_i+\beta_i)H_i\right],\\
 \Phi_\theta(\rho)&=\E_\beta[U_{\theta,\beta}\,\rho\, U_{\theta,\beta}^\dagger],
\end{split}
\end{equation}
where $\rho$ is the input state, $H_i$ is the operator $H$ of sensor $i$, and $\E_\beta$ is the average over the noise.

We consider \emph{passive} sensing. The array is exposed once, positions and couplings stay fixed, nothing acts on the sensors during the exposure, and nobody observes the noise. Everything else is free. The input can be any entangled state of the array and of further systems that are not exposed, and any measurement can follow. The precision is quantified by the quantum Fisher information (QFI) \cite{braunstein}, whose inverse is a lower bound on the variance of every unbiased estimate of $\theta$. It is the largest value that the Fisher information $\sum_y[\partial_\theta p_\theta(y)]^2/p_\theta(y)$ of the outcome probabilities $p_\theta(y)$ takes for any measurement, with an integral in place of the sum for continuous outcomes. We write $\F$ for the largest QFI that any input reaches with $n$ sensors, all of which count toward the cost. It does not depend on $\theta$, because signal and noise act through commuting operators. We say that $\F$ grows quadratically, which is also known as Heisenberg scaling, if $\F=\Theta(n^2)$, and linearly if $\F=\Theta(n)$. The symbol $\Theta$ means that an upper and a lower bound agree up to constant factors for large $n$.

The noise is Gaussian and has a finite range. We build it from independent random sources $\xi_j$, each of which reaches $q+1$ neighboring sites with the strengths $b_0,\ldots,b_q$,
\begin{equation}\label{eq:ma}
\begin{gathered}
 \beta_i=\sum_{r=0}^q b_r\xi_{i-r},\qquad B(z)=\sum_{r=0}^q b_r z^r,\\
 \xi_j\sim\N(0,s^2),\qquad s^2=\frac{\sigma^2}{\sum_{r=0}^q b_r^2},
\end{gathered}
\end{equation}
where $q\ge1$ and $b_0b_q\ne0$. The random phase of a single site then has the variance $\sigma^2>0$. The polynomial $B$, which we call the filter of order $q$, determines which spatial components the noise contains, because the noise power at the wave number $\omega$ is $s^2|B(e^{\ii\omega})|^2$. A wave number at which it vanishes is called a notch.

\begin{figure*}[t]
\centering\includegraphics[width=\textwidth]{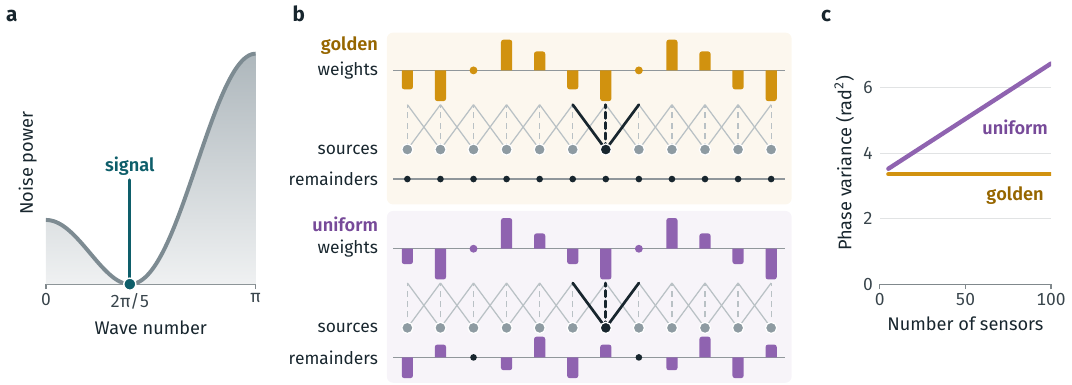}
\caption{How weights cancel the noise. (a)~Power of the noise in the running example. It vanishes at the wave number $2\pi/5$ of the signal. (b)~Every source (gray dot) reaches three sites, its own with the strength $-0.618$ (dashed) and the two neighbors with the strength $1$ (solid), as highlighted for one source. What it adds to the relative phase, the remainder, is the weighted sum over these three sites. Inside the array, shown here, it is zero at every source for the weights $1,0.618,-0.618,-1,0$ of the golden qutrit (gold), but not for the weights $1,0.5,-0.5,-1,0$ of the uniform qutrit (violet). Remainders are drawn 3.5 times larger than weights. (c)~Variance of the random phase for arrays with these weights and $\sigma=2$. With the golden weights only the two ends contribute, for every length.}\label{fig:noise}
\end{figure*}

Our running example is the filter $B(z)=1-az+z^2$ with $|a|<2$. Every source then reaches three sites. If we label it by the site in the middle, the noise is
\begin{equation}\label{eq:ma2}
 \beta_i=\xi_{i-1}-a\,\xi_i+\xi_{i+1},\qquad s^2=\frac{\sigma^2}{2+a^2}.
\end{equation}
Each source acts on its own site with the strength $-a$ and on the two neighbors with the strength $1$. The noise power $s^2(2\cos\omega-a)^2$ vanishes at $\cos\omega=a/2$. We consider a signal with five sites per period, $k_0=2\pi/5$, and place the notch exactly on it [Fig.~\ref{fig:noise}(a)]. The coefficient is then
\begin{equation}\label{eq:alpha}
 a=\alpha:=2\cos\frac{2\pi}{5}=\frac{\sqrt5-1}{2}\approx0.618,
\end{equation}
which is the inverse of the golden ratio.

\subsection{What a superposition senses}
The simplest entangled input is an equal superposition of two product states $\ket h$ and $\ket{h'}$, in which sensor $i$ occupies the level $h_i$ or $h'_i$. Such a state is often called a cat state. During the exposure, the two parts acquire different phases. Their relative phase is the sum of the fields at all sites, each multiplied by the weight $v_i=h_i-h'_i$. The weight of a site is thus the difference between two levels, which we call a gap. The gaps of a sensor form the finite set $D=A-A$, which contains zero and, with every gap, also its negative. To choose the two product states means to choose a pattern of weights $v=(v_1,\ldots,v_n)$ from this set.

The pattern decides what happens to the signal and to the noise. The signal changes the relative phase at the rate $\sum_i f_iv_i$, to which every site contributes. A source of the noise also reaches several sites, and its contributions through these sites can cancel each other. In the running example, source $j$ enters the phase with the factor
\begin{equation}\label{eq:remainder}
 r_j=v_{j-1}-a\,v_j+v_{j+1},
\end{equation}
where weights outside the array are zero. We call $r_j$ the remainder of the source, because it is what the weights leave of it. For a general filter, the remainders are the entries of $B(S)v$, where $S$ shifts a pattern by one site, $(Sv)_j=v_{j+1}$. Since the sources are independent, the random phase has the variance $s^2\sum_jr_j^2$. It reduces the visibility, which is the part of the coherence that survives, so that the QFI of the cat state is
\begin{equation}\label{eq:cat}
 F_{\rm cat}(v)=\underbrace{\Big(\sum_i f_iv_i\Big)^2}_{\text{signal}}\;
                 \underbrace{\exp\Big[-s^2\sum_j r_j^2\Big]}_{\text{squared visibility}} .
\end{equation}
A useful pattern must therefore add up the signal along the array and, at the same time, keep the sum of the squared remainders bounded.

\subsection{Weights from the corners of a pentagon}\label{sec:five}
In the running example, all remainders inside the array vanish if every weight follows from the two before it as $v_{j+1}=\alpha v_j-v_{j-1}$. The solutions of this rule are waves with the wave number of the notch. They can be pictured by a pointer that turns by $72^\circ$ from one site to the next [Fig.~\ref{fig:idea}(a)]. Its tip visits the five corners of a regular pentagon, whose size and orientation can be chosen freely, and the weights are the shadows of these corners [Fig.~\ref{fig:idea}(b)]. Whether an array can cancel the noise has thus become a question of geometry: are the shadows of all five corners among the gaps of the sensor?

We compare two sensors with three levels (qutrits),
\begin{equation}\label{eq:twoA}
 A_{\rm u}=\{0,\tfrac12,1\},\qquad A_{\rm g}=\{0,\alpha,1\},
\end{equation}
and call them the uniform and the golden qutrit. The gaps of the golden qutrit are $0$, $\pm(1-\alpha)$, $\pm\alpha$ and $\pm1$. They contain the five shadows
\begin{equation}\label{eq:pent}
 (w_0,w_1,w_2,w_3,w_4)=(1,\alpha,-\alpha,-1,0),
\end{equation}
and all remainders vanish because $\alpha^2+\alpha=1$. The two neighbors of the weight $\alpha$, for example, are $1$ and $-\alpha$. Their sum $1-\alpha=\alpha^2$ is exactly $\alpha$ times the weight between them. If this pattern is repeated along the array, only the sources at its two ends leave remainders, and the variance of the random phase stays bounded however long the array is [Fig.~\ref{fig:noise}(b,c)].

The uniform qutrit cannot achieve this with any pattern. Its weights are rational numbers, so that the sum of two neighbors is rational as well, whereas $\alpha$ times a rational weight is irrational unless this weight is zero. All remainders therefore vanish only if all weights do. The similar pattern $(1,\frac12,-\frac12,-1,0)$ leaves the remainders $-0.12$, $0.19$, $-0.19$, $0.12$ and $0$ in every period, and their squares add up along the array.

Figure~\ref{fig:idea}(c) shows what this means for the precision that cat states can reach. Up to about ten sites, neither of the two sensors has a large advantage. In longer arrays of golden qutrits, the QFI per sensor continues to grow in proportion to $n$, and at $n=100$ it is ten times larger than for uniform qutrits. For uniform qutrits it levels off, because a longer superposition collects more noise than signal. It is then better to divide the array into independent groups of about 35 sites. The next section asks whether a more complicated entangled state could rescue the uniform qutrits.
\section{A repeating pattern decides between quadratic and linear growth}\label{sec:criterion}
\subsection{The criterion}
The golden pattern works for two reasons: it cancels the noise, and it resembles the signal. We now state both conditions for a general filter. Consider a sequence $v$ of gaps on all integers that repeats after $P\ge1$ sites. We call it \emph{noise-free} if no source leaves a remainder, and \emph{protected} if it also contains the wave of the signal. As equations, these two conditions are
\begin{equation}\label{eq:cycle}
\begin{gathered}
 B(S)v=0,\\
 e^{\ii kP}=1,\qquad
 \widehat v(k):=\frac{1}{P}\sum_{j=0}^{P-1}v_j e^{-\ii kj}\ne0.
\end{gathered}
\end{equation}
The second line says that whole periods of the signal fit into the period of the pattern, and that the Fourier component of the pattern at the wave number of the signal is not zero.

\begin{theorem}[Criterion for passive sensing]\label{thm:general}
Let the levels $A$, the filter $B$, the noise strength $\sigma$ and the signal parameters $k$ and $\varphi$ be fixed. The largest QFI of a single exposure is
\begin{equation}\label{eq:criterion}
 \F=\begin{cases}
 \Theta(n^2) &\text{if a protected pattern exists},\\
 \Theta(n) &\text{otherwise}.
 \end{cases}
\end{equation}
It is sufficient to test patterns with periods $P\le|D|^q$.
\end{theorem}

The linear growth in the second case cannot be avoided with systems that are not exposed to the noise. They are not even needed to reach $\F$, because for every pure input with such a reference there is a state of the array alone with the same QFI (Lemma~\ref{lem:gauge}).

The last statement of the theorem turns the criterion into a finite test. In a noise-free pattern, any $q$ neighboring weights determine the next one. Since there are only $|D|^q$ different groups of $q$ weights, the pattern must return to its beginning after at most this many sites. In the running example, one has to follow at most 25 pairs of neighboring weights for the uniform qutrit and 49 for the golden one.

If a protected pattern exists, a cat state is sufficient. When the pattern is repeated along the array, its overlap with the signal grows in proportion to $n$. (If the pattern happens to be out of phase with the signal, a shift by one site is sufficient.) At most $2q$ sources at the ends leave remainders, so that the visibility stays above a fixed value. The QFI then grows as $n^2$, which is the fastest growth that any state of the array can reach even without noise. The other half of the theorem needs more thought.

\subsection{Why no other state does better}\label{sec:converse}
Suppose that no protected pattern exists. Then no cat state keeps both the signal and its visibility in a long array. This alone does not exclude quadratic growth, because an entangled state can contain exponentially many product states at once. The proof must apply to all of them together. Its idea is that the noise, although it is correlated, contains a part that acts on such an array like independent noise. We explain this for the uniform qutrits in the running example.

Consider a product state in which sensor $i$ is in the level $h_i$. The source $\xi_j$ gives this state a random phase that is proportional to
\begin{equation}\label{eq:seen}
 \lambda_j=h_{j-1}-\alpha h_j+h_{j+1}.
\end{equation}
This number reveals the level $h_j$ of the sensor in the middle. The levels are $0$, $\frac12$ and $1$, so that the sum of the two neighbors is rational, while $\alpha$ is irrational. Two states with different $h_j$ can therefore never have the same $\lambda_j$. Moreover, $\lambda_j$ takes only 15 different values, so that two such states always differ by a certain minimum amount.

The source multiplies the coherence between two states by a factor that depends only on their two values of $\lambda_j$ and is smaller than one if these values differ. It therefore weakens the coherence between any two states with different $h_j$. We attribute a part of this loss to a separate process, an independent random phase of sensor $j$ that is proportional to its level and has a fixed variance $\gamma>0$. This is allowed if what remains of the action of the source is still a valid noise process, which means that the matrix of the remaining factors has no negative eigenvalues. The matrix of the original factors has only positive eigenvalues, because the 15 values are all different, and a sufficiently small change preserves this property. The separation is therefore possible for a small $\gamma$ (\apref{app:criterion}). Among other noise, every sensor thus experiences independent noise of its own.

For independent noise, linear growth follows from a known argument \cite{elusive}. The signal $\theta f_j$ only shifts the mean value of the independent random phase at site $j$. The output of the array could therefore be produced by somebody who receives $n$ independent Gaussian numbers with the mean values $\theta f_j$ and the variance $\gamma$, and who then performs operations that do not depend on $\theta$. No such operation can increase the Fisher information that the numbers contain, so that
\begin{equation}\label{eq:short}
 \F\le\frac1\gamma\sum_{j=1}^nf_j^2=O(n)
\end{equation}
for every input and every measurement.

Other sensors and filters may have noise-free patterns that do not contain the signal. If such a pattern is added to a state, the levels of the sensors change, but no source inside the array notices the change. With the filter $1+z^2$, for example, every source reaches two sites at a distance of two and reveals only the sum of their levels. The pattern $1,0,-1,0$ leaves all these sums inside the array unchanged. The sources then reveal such combinations of levels instead of the single levels. This is sufficient for the argument, because the signal can be written as a sum over the combinations that are revealed, as long as no noise-free pattern contains it. \apref{app:criterion} contains the proof. It also extends the criterion to noise whose power differs from that of a filter by a factor that stays between two positive constants.

The argument depends on the small number of levels. The noise itself has no independent part if it has a notch. If, in the running example, somebody could measure the field $\theta f_i+\beta_i$ at every site directly, without the sensors, the information about $\theta$ would even grow as $n^3$, because weights that follow the wave and fade out smoothly toward the ends would collect almost no noise (\apref{app:oracle}). Levels do not enter there, so that it would be the same for both qutrits. The limit thus arises because the array sees the field only through a few levels.

\subsection{Signals that no fixed sensor can protect}
Two consequences follow immediately. If $k/(2\pi)$ is irrational, no repeating pattern contains the signal. The growth is then linear for every sensor with a finite number of levels, even if the noise vanishes exactly at the wave number of the signal. In addition, noise-free patterns alone are not enough. For a sensor with two levels (a qubit) and the filter $(z^2+1)(1-\alpha z+z^2)$, for example, the noise vanishes at $\pi/2$ and at $2\pi/5$. The qubit has noise-free patterns that repeat after four sites and protect a signal at $\pi/2$, but it has none that contains a signal at $2\pi/5$.
\section{Protection can be built into the noise or into the levels}\label{sec:design}
The criterion tells whether a given sensor is protected. A designer has the opposite question: how must the noise or the sensor be made so that a given signal is protected? According to the previous section, only signals with a rational $k/(2\pi)$ can be. We write such a signal as $k=2\pi r/m$ in lowest terms. It repeats after $m$ sites, and the pointer of Fig.~\ref{fig:idea} visits the $m$ corners of a regular polygon.

\subsection{Evenly spaced levels fail as crystals do}\label{sec:crystal}
Many sensors have evenly spaced levels. This holds for every qubit, for the uniform qutrit and for a spin of any size whose component along one axis couples to the field. All their gaps are multiples of one spacing. If the noise vanishes only at the signal, as in the running example with $a=2\cos k$, such a sensor is protected for $m=3$, $4$ and $6$ sites per period and for no other number.

These numbers are familiar from crystals, and the reason is the same. Two neighboring weights determine the position of the tip of the pointer, because they are its shadows at one site and at the next. If all gaps are multiples of one spacing, the tips that a repeating pattern visits generate a regular lattice in the plane of the pointer. From site to site the pointer turns by the angle $k$ and visits the same tips again and again, so that this lattice must be mapped onto itself by a rotation by $k$. Lattices in a plane have only two-, three-, four- and sixfold rotational symmetry, which is why a crystal cannot have the symmetry of a pentagon \cite{senechal}. More levels do not help as long as they are evenly spaced, since the tips still generate a lattice.

Quasicrystals with fivefold symmetry escape this restriction because they combine two lengths whose ratio is irrational, namely the golden ratio \cite{levine}. The golden qutrit escapes in the same way, since its gaps $1$ and $\alpha$ have this ratio. Unlike the structure of a quasicrystal, however, the pattern along the array still repeats, after five sites.

\begin{figure}[t]
\centering\includegraphics[width=\columnwidth]{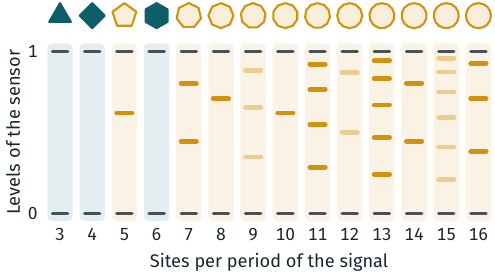}
\caption{Protected sensors for noise that vanishes only at the signal. For every number of sites per period, the levels (bars) are the different lengths of the horizontal shadows of the corners of the polygon above, measured from its center and divided by the largest one. Two levels are sufficient for the triangle, the square and the hexagon (filled), the only cases in which evenly spaced levels work. All other periods need levels at irrational ratios. Strong bars: no protected sensor has fewer levels. Pale bars: the sensor is protected, but a smaller one is not excluded.}\label{fig:design}
\end{figure}

\begin{table}[t]
\caption{Largest QFI of arrays with four sites for the noise of the running example and $\varphi=0$. In every row, one sensor is proven to be better: its QFI for an explicit input (lower bound, $>$) exceeds what the other sensor can reach with any input (upper bound, $<$). The QFI is small in the last two rows. The states and the calculation are described in \apref{app:finite}.}\label{tab:reverse}
\begin{ruledtabular}
\begin{tabular}{cccl}
Noise $\sigma$ & Uniform & Golden & Better sensor\\
\colrule
2   & $>0.38301$  & $<0.37538$ & uniform\\
3.5 & $<0.06766$  & $>0.06842$ & golden\\
5   & $<0.003424$ & $>0.011426$ & golden\\
6   & $<0.000235$ & $>0.002439$ & golden\\
\end{tabular}
\end{ruledtabular}
\end{table}

\subsection{Two ways to protect a signal}
There are two ways out, which the following theorem describes. Let $\phi(m)$ be the number of integers $j$ between $1$ and $m$ that have no common divisor with $m$ (Euler's function).

\begin{theorem}[Filter and levels]\label{thm:design}
Let $k=2\pi r/m$ in lowest terms.
\begin{enumerate}
\item If the levels lie on a grid $x_0+d_0\Z$ with $d_0>0$, the growth is quadratic if and only if the noise vanishes at all wave numbers $2\pi j/m$ for which $j$ and $m$ have no common divisor. The smallest possible order of such a filter is $\phi(m)$, and it is sufficient even for a qubit.
\item If the filter is $B(z)=1-(2\cos k)z+z^2$, quadratic growth requires
\begin{equation}\label{eq:rank}
 |A|-1\ \ge\ R(A):=\dim_{\Q}\operatorname{span}_{\Q}(A-A)\ \ge\ \frac{\phi(m)}2.
\end{equation}
The smallest number of levels of a protected sensor is $(m+1)/2$ if $m$ is an odd prime. It is $1+\lfloor m/4\rfloor$ if $m$ is twice an odd prime or a power of two.
\end{enumerate}
\end{theorem}

The first way is to shape the noise, so that it vanishes not only at the signal. For five sites per period, the wave numbers in the theorem are $\pm2\pi/5$ and $\pm4\pi/5$. The filter $1+z+z^2+z^3+z^4$ has this property. Each of its sources reaches five neighboring sites with equal strength. Even an array of qubits can cancel such noise, with the weights $1,-1,0,0,0$ in every period, because any five neighboring sites then contain each of the weights $1$ and $-1$ once.

The second way is to choose the levels. The number $R(A)$ in Eq.~\eqref{eq:rank} counts how many gaps are independent, in the sense that none of them is a sum of the others with rational factors. Evenly spaced levels have only one independent gap, however many they are, whereas a signal with $m$ sites per period requires $\phi(m)/2$. A suitable sensor can be read off from the polygon if it is turned so that the shadow of one corner falls on the center. The levels are then zero and the different distances of the other shadows from the center (Fig.~\ref{fig:design}). For five sites per period this construction gives the golden qutrit, and no protected sensor has fewer levels. For eight sites, three levels at $0$, $1/\sqrt2$ and $1$ are sufficient, whereas seven sites require four levels. The number of independent gaps alone does not guarantee protection, because the gaps that the pattern needs must also be available. \apref{app:design} contains the proofs and the bounds for other periods.

\begin{figure*}[t]
\centering\includegraphics[width=\textwidth]{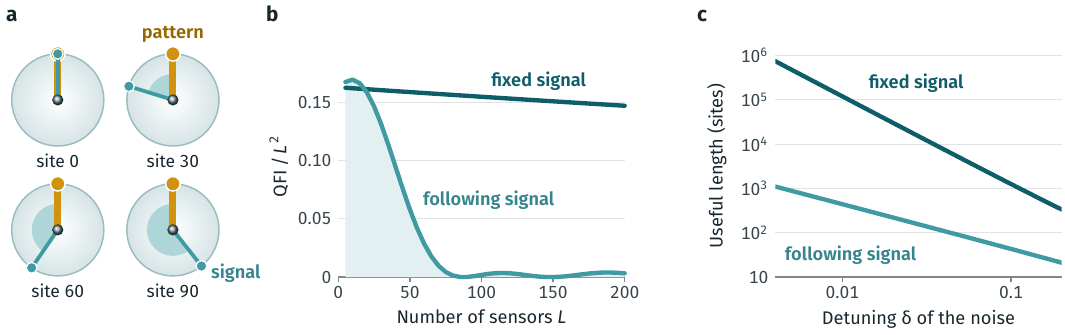}
\caption{A signal that follows the notch is lost first. The notch, the wave number at which the noise vanishes, is moved by a change $\delta$ of the filter ($\sigma=0.6$). A fixed signal stays at $2\pi/5$ (dark teal), a following signal always sits exactly at the notch (light teal). (a)~Pointers of the pattern (gold) and of the following signal (light teal) for $\delta=0.08$. The angle between them (shaded) grows by $2.4^\circ$ per site, so that they have opposite directions after 74 sites. (b)~QFI of a cat state on $L$ sites with the golden pattern, divided by $L^2$, for $\delta=0.08$. The visibility is the same for both signals. (c)~Useful length, at which the QFI per site is largest, for the best initial phase of the signal.}\label{fig:drift}
\end{figure*}

\subsection{Short arrays need a direct comparison}\label{sec:small}
The criterion concerns the growth in long arrays. In short arrays, the strength of the noise decides which sensor is better, as Table~\ref{tab:reverse} shows for four sites. At $\sigma=2$ the uniform qutrits reach a larger QFI than the golden ones, and at the three larger values of $\sigma$ it is the other way round. The protected pattern plays no role here, since it needs several periods. The golden qutrits are better there because their smallest gap, $1-\alpha$, collects less noise.

In long arrays, the protected pattern decides, and its advantage can be stated in numbers that hold for every input. At $\sigma=2.6$, for example, 200 golden qutrits in a cat state have a larger QFI than 200 qubits in any state whatsoever (Table~\ref{tab:large}).
\section{How precisely sensor, noise and signal must match}\label{sec:robust}
In an experiment, no level lies exactly at the golden ratio and no notch lies exactly at the signal. How much mismatch can an array of a given length tolerate? We answer this for the golden qutrit and allow four deviations. Three of them are shifts, of the middle level by $\epsilon$, of the coefficient of the filter by $\delta$ and of the wave number of the signal by $\kappa$,
\begin{equation}\label{eq:offsets}
 A_\epsilon=\{0,\alpha+\epsilon,1\},\quad
 a=\alpha+\delta,\quad k=k_0+\kappa .
\end{equation}
The fourth is additional independent Gaussian noise of variance $\tau^2$ at every site. The strength $\sigma>0$ of the original noise is fixed, whereas the deviations may depend on the length of the array.

\begin{theorem}[Tolerance]\label{thm:robust}
For sufficiently small known deviations,
\begin{equation}\label{eq:robust}
 \F=\Theta\!\left(n\min\{n,b^{-1}\}\right),\quad
 b=\epsilon^2+\delta^2+\tau^2+|\kappa| ,
\end{equation}
where $1/0=\infty$. The bounds hold uniformly for large $n$, even if the deviations vary with $n$.
\end{theorem}

We call $b$ the mismatch. The QFI grows quadratically up to a length of the order of $1/b$ and only linearly beyond it, where the array is best divided into independent blocks. The theorem says that no entangled input can do better than this by more than a constant factor. We call the length at which the QFI per site of a single cat state is largest the useful length. It is of the order of $1/b$ as well.

Separate cat states on blocks of the useful length reach the growth in Eq.~\eqref{eq:robust}. The upper bound must again hold for superpositions of arbitrarily many product states. The argument of Sec.~\ref{sec:converse} remains valid, but its bound is too weak if the middle level or the wave number of the signal is slightly wrong. The proof therefore uses a second method (Appendices~\ref{app:gauge} and~\ref{app:robust}).

For quadratic growth up to $n$ sites, $b$ must be at most of the order of $1/n$. This limits the errors $|\epsilon|$ and $|\delta|$ and the strength $\tau$ of the independent noise to the order of $n^{-1/2}$, and the shift $|\kappa|$ of the signal to the order of $1/n$.

The shift of the wave number of the signal is thus the most critical deviation, since it enters $b$ linearly and not squared. The reason can be seen in the pointer picture. If a level or the notch is slightly wrong, every source leaves a small remainder, and the variance of the random phase is the sum of the \emph{squares} of these remainders. A shift of the signal adds no noise at all. It lets the pointer of the signal turn a little more or less per site than the pointer of the pattern [Fig.~\ref{fig:drift}(a)]. After about $1/|\kappa|$ sites the two point in clearly different directions, and the contributions of further sites begin to cancel those of the first ones.

This has a surprising consequence if the noise changes. Suppose that the filter is detuned by $\delta$, so that the notch moves. If the signal stays at $2\pi/5$, an array of $n$ sites tolerates a detuning of the order of $n^{-1/2}$. If the signal follows the notch, so that it always sits exactly at the minimum of the noise, $|\kappa|$ grows in proportion to $|\delta|$, and the tolerated detuning is only of the order of $1/n$. It is thus better if the signal keeps the wave number of the pattern than if it stays where the noise vanishes. For $\delta=0.08$ and $\sigma=0.6$, the useful length is about 2000 sites in the first case and about 50 in the second [Fig.~\ref{fig:drift}(c)].

In an experiment, the notch may drift slowly, so that the detuning and with it the useful length differ from session to session. The information averaged over all sessions can then show an advantage that a few of the sessions do not have \cite{fisherglassmetrology}. The precision that can be guaranteed is decided by these few sessions and not by the average \cite{fisherglasses}. If every session has to succeed, the blocks should therefore only be as long as the largest expected detuning allows.
\section{An unknown amplitude can be measured with the full gain}\label{sec:risk}
A large QFI guarantees that small changes around a known amplitude can be resolved. It does not guarantee that an unknown amplitude can be found, because the relative phase of a cat state is only known up to multiples of $2\pi$. The longer the array, the more amplitudes lead to the same result. Short arrays remove this ambiguity, but they are less precise. What precision remains if all measurements that are needed to remove the ambiguity are counted?

To answer this question, we allow repeated exposures (shots) of arrays with the lengths $\ell_1,\ell_2,\ldots$. Every array begins at site 1, experiences a new realization of the noise and is measured at the end. Later lengths and states may depend on earlier outcomes, but no quantum memory connects the shots. The cost is the total number of exposed sensors, $\sum_j\ell_j\le N$. The amplitude can lie anywhere in an interval that has to be sufficiently small but does not shrink when $N$ grows. A strategy is judged by its mean squared error at the worst amplitude.

\begin{theorem}[Error on a fixed interval]\label{thm:risk}
Under the assumptions of Theorem~\ref{thm:robust}, there is a constant $\theta_0>0$, independent of $N$ and of the small deviations, such that the smallest possible worst-case error is
\begin{equation}\label{eq:risk}
 \cR_N:=\inf_{\mathcal P,\widehat\theta}\ \sup_{|\theta|\le\theta_0}
 \E_\theta[(\widehat\theta-\theta)^2]
 =\Theta\!\left(\frac{1}{N\min\{N,b^{-1}\}}\right).
\end{equation}
Here $\mathcal P$ ranges over the allowed strategies and $\widehat\theta$ over the estimators. The deviations are the same in all shots.
\end{theorem}

\begin{figure}[t]
\centering\includegraphics[width=\columnwidth]{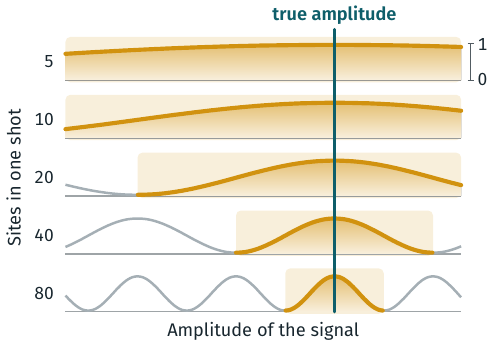}
\caption{Short arrays show long arrays the right fringe. Each curve is the probability of one measurement outcome for a cat state as a function of the amplitude. From row to row, the array becomes twice as long and its fringes half as wide. Shaded: the range that is known before the shot. For the shortest array this is the whole interval. For every longer array it is what the shorter ones have left, and it contains only one fringe (gold).}\label{fig:ladder}
\end{figure}

If everything matches, the error decreases as $1/N^2$, although the amplitude is known only to lie in an interval that does not shrink. With a fixed mismatch, it eventually decreases as $b/N$. The full gain is therefore not restricted to small changes around a known value.

A strategy that achieves this doubles the length of the array from step to step (Fig.~\ref{fig:ladder}), as in other forms of phase estimation \cite{higgins,hayashi}. The shortest array has only one fringe in the interval. Repeated measurements in two bases give its phase, and thereby an estimate of the amplitude that is good enough to select the right fringe of the array of twice the length. The last and longest arrays then determine the precision. If the signal is shifted, doubling the length no longer doubles the phase exactly. As long as the length stays below a fixed fraction of $1/b$, however, the ratio of two successive phases lies between $3/2$ and $5/2$, which is sufficient to find the right fringe. The short arrays increase the cost only by a constant factor. \apref{app:risk} contains the proof, and \apref{app:calib} treats a fixed signal and a sensor whose middle level is not known exactly.
\section{Discussion}
An entangled state of an array is a superposition of parts in which the sensors occupy different levels. The field at a site therefore enters with a weight that is the difference between two levels, and a sensor with a fixed coupling and a few levels offers only a few weights. These weights, and not the noise alone, decide whether the quadratic growth survives in long arrays. It is necessary that the spatial spectrum of the noise vanishes at the wavelength of the signal, but it is not sufficient. With the available weights, the contributions of the noise from different sites must also cancel exactly while those of the signal add up, because even a small remainder at every site grows along the array to a large one. Whether they can do so is decided by a finite test, and a negative answer is final: no entangled state, no noiseless reference and no measurement restores the quadratic growth as long as nothing acts on the sensors during the measurement.

This makes the levels of a sensor a quantity that is worth designing. Suppose that the signal repeats after five sites and that the noise vanishes only at its wavelength. Sensors with evenly spaced levels then fail, however many levels they have, whereas three levels are sufficient if the middle one divides the distance between the others in the golden ratio. For other periods, suitable levels can be constructed in the same way, and more than three of them can be necessary (Fig.~\ref{fig:design}). The task for an experiment is to realize a coupling with such levels, for example through a quadratic term in the response of a spin, in the same way for the signal and for the noise.

It is essential that the couplings are fixed and that a sensor has only a few levels. A coupling that can be adjusted continuously could follow the signal directly (\apref{app:oracle}). A sensor with very many evenly spaced levels could also come close to the ideal weights, but the number of its levels must then grow with the array. In the example with five sites per period, a number of the order of $n^{1/4}$ is sufficient for quadratic growth up to $n$ sites, so that an array that is ten thousand times longer needs only ten times as many levels. It is open whether the best entangled state can manage with even fewer, because we can exclude this only for superpositions of two product states (\apref{app:grid}). In short arrays, finally, a sensor without protection can be the better one, so that a sensor for a given length has to be chosen by a direct comparison.

A further open question is how much a sensor can learn about its own levels while it measures. If the middle level is slightly wrong, the array collects over every period the same phase as a perfect array would collect from a signal with a slightly different amplitude. This phase alone can therefore not tell a wrong level from a different amplitude (\apref{app:calib}), but the visibility can carry additional information. The best joint precision for amplitude and level would show the cost of learning a level during the measurement.

Sensors are often chosen for the strength of their coupling to a field. If the noise is known, it can be more important to choose them for the spacing of their levels.

\section*{Data availability}
All numbers in the figures and tables follow from the equations of this paper and from the weights listed in \apref{app:finite}. No other data were used.

\appendix
\section{Proof of the criterion}\label{app:criterion}
This appendix proves Theorem~\ref{thm:general}. We first calculate the QFI of one superposition. We then show that a protected pattern gives quadratic growth. If there is no such pattern, we split the noise into an independent part and a rest, which limits every input. The last subsection extends the result to other noise spectra.

\subsection{Information in one superposition}
A product state $\ket h$ is specified by the levels $h=(h_1,\ldots,h_n)\in A^n$ of all sensors, which we call a configuration. In this state, the signal operator $G=\sum_i f_iH_i$ has the eigenvalue $g_h=\sum_i f_i h_i$. For two configurations with the difference $v=h-h'$, the independence of the sources gives
\begin{equation}\label{eq:kernel}
\begin{split}
 \Phi_\theta(\ket h\bra{h'})&=
 e^{-\ii\theta(g_h-g_{h'})}K_{hh'}\ket h\bra{h'},\\
 K_{hh'}&=\prod_{t=1-q}^{n}
 \exp\!\left[-\frac{s^2}{2}\big((B(S)v)_t\big)^2\right].
\end{split}
\end{equation}
In the space spanned by the two configurations, an equal superposition has a Bloch vector on the equator. Its length is $K_{hh'}$, and it rotates at the rate $g_h-g_{h'}$ when $\theta$ changes. A measurement of the component tangent to this rotation gives Eq.~\eqref{eq:cat}, in which $\sum_jr_j^2=\norm{B(S)v}_2^2$. For a superposition with the probabilities $p$ and $1-p$, the QFI is $4p(1-p)F_{\rm cat}(v)$, by the formula for the QFI of a qubit or by direct diagonalization. The two quadratures used below are the Pauli $X$ and $Y$ measurements in this two-dimensional space, with the sign chosen so that the phase is positive.

Two bounds hold for every sensor. Without noise, the span of the signal operator is $\Delta\sum_i|f_i|$. The QFI of a pure state is four times the variance of this operator, and neither the removal of a reference nor noise that does not depend on $\theta$ can increase it. Hence
\begin{equation}\label{eq:baseline}
 \frac{e^{-\sigma^2\Delta^2}\Delta^2}{q+1}\norm f_2^2
 \ \le\ \F\ \le\ \Delta^2\Big(\sum_i |f_i|\Big)^2 .
\end{equation}
For the lower bound, divide the sites into the $q+1$ residue classes modulo $q+1$ and choose the class with the largest sum of $f_i^2$. No two of its sites share a source. Prepare each of them in an equal superposition of the lowest and the highest level and all other sites in eigenstates. The outcomes are then independent, and each of them contributes $e^{-\sigma^2\Delta^2}\Delta^2 f_i^2$. Since $\norm f_2^2=n/2+O_k(1)$ by a geometric sum, the lower bound is linear in $n$. For inputs that are separable between the sites, with local references, the QFI without noise is at most $\Delta^2\norm f_2^2$ by additivity and convexity.

\subsection{Patterns and the ends of the array}
For a protected pattern, choose a shifted copy $v_{i+t}$ whose mean overlap $c$ with $\cos(ki+\varphi)$ is not zero. A shift by $t$ sites rotates the complex coefficient $\widehat v(k)$ by $e^{\ii kt}$. Its real projections for $t=0$ and $t=1$ cannot both vanish, since $\sin k\ne0$. If the chosen pattern is cut off at the ends of the array $[1,n]$, the signal changes the phase at the rate $cn+O(1)$. At most $2q$ sources have a nonzero remainder, and each remainder is bounded by $\Delta\sum_r|b_r|$. Every entry is a gap of the sensor, so that Eqs.~\eqref{eq:cat} and \eqref{eq:baseline} give quadratic growth.

For the converse, consider all groups of $q$ neighboring weights, that is, the elements of $D^q$. Connect each group to the next one, which is obtained by a shift of one site and by adding the weight that $\sum_{r=0}^{q}b_r v_{j+r}=0$ requires, whenever this weight belongs to $D$. Every group has at most one successor and at most one predecessor, because $b_0b_q\ne0$. A path with more than $|D|^q$ groups must visit one of them twice, and since successor and predecessor are unique, the whole path then lies on a closed cycle. This proves the bound on the period. It gives a finite test if one can decide whether two of the numbers involved are exactly equal.

Let $\Lambda$ be the set of all wave numbers that occur in noise-free patterns, written as complex numbers $\lambda$ of modulus one. For a pattern of period $P$, we thus include $\lambda$ if $\lambda^P=1$ and $\sum_{j=0}^{P-1}v_j\lambda^{-j}\ne0$. The set is finite, closed under conjugation and contained in the set of zeros of $B$. If no protected pattern exists, $e^{\ii k}\notin\Lambda$. Define
\begin{equation}
\begin{gathered}
 C(z)=\prod_{\lambda\in\Lambda}(z-\lambda),\qquad
 d=\deg C,\\ Q_j=(C(S)H)_j,\qquad 1-d\le j\le n ,
\end{gathered}
\end{equation}
where an empty product is one and the operators $H_i$ are zero outside the array. The coefficients of $C$ are real. Applied to any noise-free pattern, $C(S)$ gives zero, but it does not remove the wave of the signal.

\subsection{An independent part of the noise}\label{app:factor}
Take an integer $R>|D|^q+d+q$ and a window of $W=2R+1$ sources around each site $j$. For a configuration $h$ let
\begin{equation}
\begin{split}
 L_j(h)&=\big((B(S)h)_t\big)_{t=j-R}^{j+R},\\
 Q_j(h)&=(C(S)h)_j .
\end{split}
\end{equation}
The vector $L_j(h)$ is all that the sources in the window see of the configuration. We call it the label of $h$. The number $Q_j(h)$ is the eigenvalue of $Q_j$. If two configurations have the same label, $L_j(h)=L_j(h')$, their difference has no remainders in the window. By the argument above, this segment lies on a noise-free pattern, so that $Q_j(h)=Q_j(h')$. The argument also holds at the ends of the array, because $0\in D$ and labels beyond the range of the sources vanish. Each label in a window therefore determines one eigenvalue of $Q_j$.

Split each source into independent Gaussian parts of variance $s^2/W$, one for each window that contains it. There are at most $W$ such windows, and any variance that is left over is kept as an independent factor. For a fixed window, denote the distinct labels by $L_u$ and their eigenvalues by $x_u$, and define
\begin{equation}\label{eq:gram}
\begin{split}
 K^{(j)}_{uv}&=\exp[-s^2\norm{L_u-L_v}_2^2/(2W)],\\
 \widetilde K^{(j)}_{uv}&=K^{(j)}_{uv}\exp[\gamma(x_u-x_v)^2/2].
\end{split}
\end{equation}
The first matrix is strictly positive definite. Its quadratic form is the integral of the squared modulus of a finite sum of exponentials with a Gaussian weight that is positive everywhere. If the integral is zero, the sum vanishes on every line. On a line on which the projections of the labels are distinct, its successive derivatives at zero form an invertible Vandermonde system, so that all coefficients are zero.

There are only finitely many possible sets of labels, including those of windows that are cut off at the ends, because $A$, $R$ and $q$ are fixed. A single $\gamma>0$ therefore makes every $\widetilde K^{(j)}$ positive semidefinite. Explicitly, for $m$ labels with the smallest eigenvalue $\mu>0$ of $K^{(j)}$ and the largest difference $D_x=\max_{u,v}|x_u-x_v|$, it is sufficient that $m(e^{\gamma D_x^2/2}-1)\le\mu/2$. This inequality bounds the operator norm of the change.

A positive semidefinite matrix with ones on the diagonal defines a channel that multiplies a density matrix entry by entry in the basis of the configurations (a Schur multiplier). A Gram decomposition of the matrix provides diagonal Kraus operators whose squared moduli sum to one on each configuration. Repeating rows and the corresponding columns for equal labels preserves positivity. The entrywise product of the matrices $\widetilde K^{(j)}$ in Eq.~\eqref{eq:gram}, extended in this way to all configurations, and of the factors that were left over defines a channel $\widetilde{\mathcal D}_n$ that does not depend on $\theta$. Let $\mathcal D_{\gamma,Q}$ be the average over conjugation by $e^{-\ii XQ}$ with $X\sim\N(0,\gamma)$, and let $\mathcal U_\theta$ be the channel of the signal without noise. Then
\begin{equation}\label{eq:factor}
 \Phi_\theta=\widetilde{\mathcal D}_n\circ
 \left(\mathop{\circ}_{j=1-d}^{n}\mathcal D_{\gamma,Q_j}\right)\circ\mathcal U_\theta .
\end{equation}
The factors commute. The equality holds for every matrix element, including arbitrary degeneracy indices, and it remains valid if the identity acts on any reference.

Because the operators are zero outside the array, $\sum_j e^{\ii kj}Q_j=C(e^{-\ii k})\sum_i e^{\ii ki}H_i$. In particular,
\begin{equation}
 G=\sum_{j=1-d}^n w_j Q_j,\qquad
 w_j=\operatorname{Re}\!\left[\frac{e^{\ii(kj+\varphi)}}{C(e^{-\ii k})}\right].
\end{equation}
Draw independent numbers $X_j\sim\N(\theta w_j,\gamma)$, apply the rotations generated by $Q_j$, and then apply $\widetilde{\mathcal D}_n$. For any input and any measurement, the outcomes are obtained from these classical numbers by a process that does not depend on $\theta$. Such a process cannot increase the Fisher information, so that
\begin{equation}\label{eq:cs}
 \F\le\frac{1}{\gamma}\sum_j w_j^2\le\frac{n+d}{\gamma |C(e^{\ii k})|^2}.
\end{equation}
Together with Eq.~\eqref{eq:baseline}, this proves Theorem~\ref{thm:general}. The observables $Q_j$ may involve several sites. This is necessary if a noise-free pattern exists at another wave number. For example, a qubit with $B(z)=(z^2+1)(1-\alpha z+z^2)$ can protect $k=\pi/2$ but cannot protect $2\pi/5$ by Theorem~\ref{thm:design}.

\subsection{Other noise spectra}\label{app:sandwich}
Consider a real stationary Gaussian field with zero mean and the spectral density $J(\omega)$. Its covariance on the array is $\Sigma_{ij}=(2\pi)^{-1}\int_{-\pi}^{\pi}e^{\ii(i-j)\omega}J(\omega)\,\dd\omega$. Suppose that there are fixed constants $0<c_-\le c_+<\infty$ with
\begin{equation}\label{eq:sandwich}
 c_-|B(e^{\ii\omega})|^2\le J(\omega)\le c_+|B(e^{\ii\omega})|^2
\end{equation}
for almost every $\omega$. Then Theorem~\ref{thm:general} holds with the same test for patterns. To see this, integrate with the weight $|\sum_j v_j e^{\ii j\omega}|^2$, which orders the three covariances on the finite array as quadratic forms. A larger covariance is obtained by adding independent Gaussian phases whose covariance is the difference. This addition is a further channel that does not depend on $\theta$, so that the largest QFI cannot increase. The two fields that bound $J$ have the same growth, which proves the statement. For example, a positive continuous factor in the spectrum does not change the test, even if it extends the correlations to arbitrarily large distances.
\section{Design of filters and levels}\label{app:design}
This appendix proves Theorem~\ref{thm:design} and gives explicit sensors for all periods. The last subsection treats the filters $1-az+z^2$, to which the running example belongs, in more detail and calculates how much independent noise can be extracted for a qubit.

\subsection{Levels on a grid}
For a pattern of period $P$ on a grid with the spacing $d_0$, the polynomial $W(z)=\sum_{j=0}^{P-1}(v_j/d_0)z^j$ has integer coefficients. If the pattern is protected for the signal $k=2\pi r/m$, then $m\mid P$ and $W(e^{-\ii k})\ne0$. All primitive $m$th roots of unity, that is, the numbers $e^{2\pi\ii j/m}$ with $\gcd(j,m)=1$, have the same minimal polynomial over $\Q$, the cyclotomic polynomial $\Phi_m$. If $W$ vanished at one of them, it would vanish at all. The pattern therefore contains every primitive wave number, each of them must be a zero of $B$, and $\Phi_m\mid B$ over $\R$. This argument does not require the coefficients of the filter to be rational.

Conversely, choose any gap $g>0$ in $D$. In the ring $\Z[z]/(z^m-1)$ form
\begin{equation}\label{eq:crt}
 W_m(z)=\prod_{\substack{p\mid m\\p\ \mathrm{prime}}}(1-z^{m/p}).
\end{equation}
The sums of the exponents $m/p$ over different subsets of primes are distinct modulo $m$. To see this, consider a relation $\sum_{p\mid m}c_p m/p=0\bmod m$ with $c_p\in\{-1,0,1\}$. Its reduction modulo the full power of $p$ that divides $m$ gives $p\mid c_p$ and hence $c_p=0$. The coefficients of $W_m$ are therefore $-1$, $0$ or $1$. At $e^{2\pi\ii j/m}$ the product is nonzero exactly if $\gcd(j,m)=1$. The cyclic sequence of coefficients, multiplied by $g$, is thus a pattern of gaps that contains exactly the primitive wave numbers, and every filter that is divisible by $\Phi_m$ cancels it. The choice $B=\Phi_m$ has the smallest order $\phi(m)$. For $m=5$, for example, $W_5=1-z$ gives the weights $(1,-1,0,0,0)$ of a qubit for the filter of fourth order in the main text.

\subsection{Independent gaps and explicit sensors}
For the filter in Eq.~\eqref{eq:ma2} with $a=2\cos k$, a protected pattern obeys $av_j=v_{j-1}+v_{j+1}$. The space $V=\operatorname{span}_{\Q}\{v_j:j\in\Z\}$ is therefore mapped into itself by multiplication with $a$. Let $t$ be the degree of $a$ over $\Q$. For any nonzero $v\in V$, the elements $v,av,\ldots,a^{t-1}v$ are independent over the rational numbers, because otherwise a polynomial of lower degree would vanish at $a$. The primitive root $\zeta=e^{\ii k}$ solves $z^2-az+1=0$ and is not real, while $\Q(a)$ is real. Hence $[\Q(\zeta):\Q(a)]=2$ and $t=\phi(m)/2$. Since the gaps from any one level span all gaps, this proves Eq.~\eqref{eq:rank}.

For the smallest number of levels, let $s_m=\max_j|\sin(kj)|$ and take
\begin{equation}\label{eq:sensors}
 v_j=\frac{\sin(kj)}{s_m},\qquad A=\{0\}\cup\{|v_j|:0\le j<m\}.
\end{equation}
These are the lengths of the shadows in Fig.~\ref{fig:design}. Every weight $v_j$ is, up to its sign, a gap between one of these levels and zero, and the pattern has a nonzero coefficient at the signal. For odd $m$, the pairs $j$ and $-j$ have the same magnitude, so that there are at most $(m-1)/2$ nonzero magnitudes. For even $m$, the magnitude of the sine does not change under a shift by half a period or under a reflection. The representatives $1,\ldots,\lfloor m/4\rfloor$ are then sufficient after a permutation by $r$. The upper and the lower bound agree for odd primes, for twice an odd prime and for powers of two. This proves Theorem~\ref{thm:design}.

\subsection{Filters of second order}\label{app:local}
We write $(B_av)_j=v_{j-1}-av_j+v_{j+1}$ for the remainders in Eq.~\eqref{eq:remainder}. The real solutions of $B_av=0$ are linear combinations of $\cos(kj)$ and $\sin(kj)$ with $k=\arccos(a/2)$. Every nonzero periodic solution therefore contains the signal. For a fixed set $A$, all candidates for $a$ can be listed as $(x+z)/y$ with $x,y,z\in D$, $y\ne0$ and $|a|<2$. For each candidate, a pair of neighboring weights $(x,y)$ is followed by $(y,ay-x)$ if $ay-x\in D$. If this rule has no closed cycle apart from zero, then $C=1$ in Eq.~\eqref{eq:factor}, and the extracted noise acts on each site separately.

For levels on a grid, only $a=-1$, $0$ and $1$ allow a protected pattern. This follows from Theorem~\ref{thm:design} and also directly. Scale the pattern to integers. A nonzero entry requires that $a=p/t$ is rational, in lowest terms with $t>0$. The rule $av_j=v_{j-1}+v_{j+1}$ then requires $t$ to divide every entry. Repeating this after a division by $t$ shows that $t=1$. Conversely, at each of the three values the pattern
\begin{equation}\label{eq:resword}
 w_j=\frac{\sin((j+1)k)}{\sin k}\in\{-1,0,1\}
\end{equation}
has the period $3$, $4$ or $6$, respectively, and can be multiplied by any nonzero gap. For any other rational $a=p/t$ and scaled gaps of magnitude at most $M$, a window of radius $R$ with $t^{R+1}>M$ is sufficient to show that the central difference is zero, because each division uses up one equation at each end. For irrational $a$, one central equation is sufficient.

If a solution is cut off to $n\ge2$ sites, the only possible remainders are $v_1$, $-v_0$, $-v_{n+1}$ and $v_n$ at the sources $0$, $1$, $n$ and $n+1$, where the infinite sequence is used on the right-hand side. Thus
\begin{equation}\label{eq:edges}
 \norm{B_a v_{\rm trunc}}_2^2=v_1^2+v_0^2+v_{n+1}^2+v_n^2\le4\Delta^2 .
\end{equation}
For the qubit with the levels $0$ and $1$ at $a=0$ and $\varphi=0$, Eq.~\eqref{eq:resword} gives exactly the QFI $e^{-\sigma^2}\lfloor n/2\rfloor^2$.

For the qubit at $a\notin\Z$, a single label $\lambda=h_{j-1}-ah_j+h_{j+1}$ determines $h_j\in\{0,1\}$. Order the distinct labels by this value. The Gaussian Gram matrix for the source with its full variance $s^2$ then has the blocks $\left(\begin{smallmatrix}P&C_0\\C_0^\trans&Q\end{smallmatrix}\right)$, with at most six labels in the interior and four at a single end. The extraction of the variance $\gamma$ multiplies the off-diagonal blocks of the remaining noise by $e^{\gamma/2}$. A Schur complement gives the largest variance for this splitting,
\begin{equation}\label{eq:gamma}
 \gamma_*=\min_{\text{types of windows}}\big[-2\log\norm{P^{-1/2}C_0Q^{-1/2}}_{\rm op}\big]>0 ,
\end{equation}
where $\norm{\cdot}_{\rm op}$ is the largest singular value. Near one of the special values $a_0\in\{-1,0,1\}$, $\gamma_*=\Theta((a-a_0)^2)$ for $n\ge3$. In the interior, two labels from opposite groups approach each other with the separation $|a-a_0|$, so that their two-by-two minor requires $\gamma_*\le s^2(a-a_0)^2$. For the reverse bound, replace one Gaussian vector of each such pair by its divided difference with the other. The transformed Gram matrix has a uniform positive lower bound by \apref{app:cluster}. The transformation has a norm of order $|a-a_0|^{-1}$, which gives a smallest eigenvalue of the order of at least $(a-a_0)^2$ before the transformation. The bound after Eq.~\eqref{eq:gram} completes the argument.
\section{Bounds for all inputs from the environment}\label{app:gauge}
The proof of the tolerance uses a second way to bound a channel. It represents the noise by a fictitious environment that learns about the configuration of the sensors. If a measurement on this environment can estimate the signal eigenvalue $g_h$ accurately for every configuration $h$, most of the phase that the signal imprints can be removed by an operation on the environment. This limits what the sensors can reveal.

Let the environment acquire a unit vector $\ket{E_h}$ if the sensors are in the configuration $h$. For the noise in Eq.~\eqref{eq:kernel}, one can take a product of the vectors
\begin{equation}
\begin{gathered}
 E_\lambda(x)=e^{\ii\lambda x}\quad\text{in }L^2(\N(0,s^2)),\\
 \ip{E_\lambda}{E_{\lambda'}}=e^{-s^2(\lambda-\lambda')^2/2}
\end{gathered}
\end{equation}
with one label $\lambda=(B(S)h)_t$ for each source. The sensors have no access to this environment.

\begin{lemma}[Environment formula]\label{lem:gauge}
Consider a finite dephasing channel whose conditional environment states do not depend on $\theta$ and whose signal eigenvalues are $g_h$. Then
\begin{equation}\label{eq:gauge}
 \F=4\inf_{X=X^\dagger}\max_h\norm{(X-g_h\qid)\ket{E_h}}^2 .
\end{equation}
The infimum is over Hermitian operators on the span of the environment vectors. For every pure input with a reference, there is a state of the sensors alone with the same QFI, so that a reference does not increase $\F$. In particular, every estimator $\widehat g$ that is obtained from the environment and has finite conditional second moments gives
\begin{equation}\label{eq:estim}
 \F\le4\max_h\E[(\widehat g-g_h)^2\mid h].
\end{equation}
\end{lemma}

\begin{proof}
Purify the input with a reference. Collect all components with a given configuration, including degeneracies, into normalized orthogonal vectors $\ket{\chi_h}$ of sensors and reference with the probabilities $p_h$. A purification of the output is
\begin{equation}
 \sum_h\sqrt{p_h}\,e^{-\ii\theta g_h}\ket{\chi_h}\ket{E_h}.
\end{equation}
For fixed $p$, the variational formula for the QFI \cite{escher,zhou} minimizes four times the squared norm of the derivative after a unitary operation on the environment, with the parallel component removed. The generator of this operation is an arbitrary Hermitian $X$ with the sign convention $e^{\ii\theta X}$, and a scalar shift of $X$ removes the parallel component. Because the $\ket{\chi_h}$ are orthogonal, the exact QFI is
\begin{equation}\label{eq:puregauge}
 F(p)=4\inf_{X=X^\dagger}\sum_h p_h\norm{(X-g_h\qid)\ket{E_h}}^2 .
\end{equation}
Compression to the finite span can only reduce each squared norm. Every distribution $p$ can be realized without a reference by a superposition of one representative for each configuration. Mixed inputs cannot improve the optimum, because they can be purified. The objective is affine in $p$ on a compact simplex and convex and continuous in $X$. The minimax theorem for such functions \cite{sion} allows the two extrema to be exchanged, which proves Eq.~\eqref{eq:gauge}. For Eq.~\eqref{eq:estim}, extend the measurement to one with an orthogonal register for the outcomes and take $X$ diagonal there with the entries $\widehat g$. For continuous outcomes the same compression is well defined, because the conditional second moments are finite.
\end{proof}

\subsection{Labels that nearly coincide}\label{app:cluster}
With small deviations, some labels lie close to each other, and the environment can hardly distinguish them. We need two properties of such labels. Consider a fixed finite set of labels that is divided into groups. The labels in each group approach one real center $c$, and different centers stay separated. The variance of the Gaussian stays in a compact subinterval of $(0,\infty)$. Labels that coincide within a group are merged. All constants below are uniform as the groups shrink.

\paragraph*{Reading the group with a constant probability.}
There is a measurement on the environment that returns the correct center with a probability $p_c>0$, which is the same for all labels, and otherwise reports a failure. To prove this, denote the Gram matrix of the distinct vectors by $K$ and its block diagonal part, with one block per group, by $K_{\rm b}$. In each group with the ordered labels $\lambda_{c0},\ldots,\lambda_{c,r_c-1}$, change the basis to the Newton divided differences $b_{ca}=E[\lambda_{c0},\ldots,\lambda_{ca}]$ with $0\le a<r_c$. A divided difference of order zero is the vector itself. For a higher order $a$, one subtracts the two consecutive differences of order $a-1$ and divides by the distance between the outer labels.

In the integral representation, a divided difference is an average of the $a$th derivative over convex combinations of the labels with the total weight $1/a!$. The bounds on Gaussian moments give uniform convergence in norm to $(\ii x)^a e^{\ii cx}/a!$, even for arbitrarily small ratios between the separations. The limiting functions are linearly independent. In any exponential polynomial that vanishes, the product of $(\partial_x-\ii c')^{r_{c'}}$ over the other centers $c'\ne c$ isolates the polynomial at $c$ and acts invertibly on its coefficients. The Gram matrix in the new basis is therefore uniformly bounded from above and away from zero. Compactness in the variance and the finite number of possible group sizes make the bounds uniform.

The change of basis is block diagonal. In this basis, the transformed $K_{\rm b}$ is the block diagonal part of the transformed $K$, so that $K-p_c K_{\rm b}\succeq0$ for a sufficiently small fixed $p_c\in(0,1)$. The measurement can be written explicitly with the isometry
\begin{equation}
 \ket{E_\lambda}\ \longmapsto\
 \sqrt{p_c}\ket c\ket{E_\lambda}\ \oplus\ \sqrt{1-p_c}\ket{r_\lambda},
\end{equation}
where the $\ket c$ are orthogonal and the failure vectors $\ket{r_\lambda}$ have the Gram matrix $(K-p_cK_{\rm b})/(1-p_c)$. This map preserves inner products. One reads whether the measurement was successful and, if so, the center. If the environment is a product, measurements on its factors succeed independently of each other for a given configuration.

\paragraph*{Estimating a value within a group.}
Suppose in addition that $\lambda_{cj}=c+t d_{cj}$ with $0<|t|\ll1$, where the slopes $d_{cj}$ are uniformly bounded and uniformly separated within each group, and that each group has at most $r$ distinct labels. Assign bounded real target values $h_{cj}$ to the labels. Then there is a Hermitian operator $X$ with
\begin{equation}\label{eq:cluster}
\begin{gathered}
 \bra{E_{\lambda_{cj}}}X\ket{E_{\lambda_{cj}}}=h_{cj},\\
 \norm{(X-h_{cj}\qid)\ket{E_{\lambda_{cj}}}}^2
 \le C |t|^{-2\lceil(r-1)/2\rceil}.
\end{gathered}
\end{equation}
In particular, three labels close to each other cost only a centered second moment of order $t^{-2}$.

To construct $X$, let $\eta_{ca}$ be the basis dual to the divided differences, so that $\ip{\eta_{ca}}{b_{c'a'}}=\ind_{c=c'}\ind_{a=a'}$. The norms of these vectors are uniformly bounded because of the bound on the Gram matrix. Newton interpolation gives
\begin{equation}
\begin{gathered}
 \ip{\eta_{ca}}{E_{\lambda_{c'j}}}=
 \begin{cases}t^a P_{ca}(d_{cj})&c=c',\\0&c\ne c',\end{cases}\\
 P_{ca}(u)=\prod_{l=0}^{a-1}(u-d_{cl}),\qquad P_{c0}=1 .
\end{gathered}
\end{equation}
Put $s_c=\lceil(r_c-1)/2\rceil$ and $u_{ca}=t^{-a}\eta_{ca}$ for $a\le s_c$. For $0\le l<r_c$ choose $a_l=\min(l,s_c)$ and $a'_l=l-a_l$. Interpolate the target values at their slopes by a polynomial of degree at most $r_c-1$ and expand it as $\sum_l z_{cl}P_{ca_l}P_{ca'_l}$. These products are monic and have successive degrees. The separation of the slopes bounds the coefficients of the interpolation, and the triangular change of basis is uniformly bounded. Set
\begin{equation}
 X=\sum_{c,l}\frac{z_{cl}}2\left(\ket{u_{ca_l}}\bra{u_{ca'_l}}+
                                  \ket{u_{ca'_l}}\bra{u_{ca_l}}\right).
\end{equation}
The overlaps give the prescribed expectation values exactly. On a label from group $c$, the overlaps are bounded, and the norms of the vectors grow at most as $|t|^{-s_c}$. The squared norm of the resulting vector gives Eq.~\eqref{eq:cluster}.
\section{Proof of the tolerance}\label{app:robust}
This appendix proves Theorem~\ref{thm:robust}. Independent blocks of the useful length give the lower bound. For the upper bound, we bound the QFI separately for each of the four deviations and then combine the results. The shift of the signal needs most of the work.

\subsection{Independent blocks}\label{app:blocks}
Use the repeating pattern $w^\epsilon=(1,\alpha+\epsilon,-\alpha-\epsilon,-1,0)$, with indices that start at zero. At $a=\alpha$ its five remainders are $\epsilon(1,-1-\alpha,1+\alpha,-1,0)$. A change of $a$ to $\alpha+\delta$ subtracts $\delta w^\epsilon$ from them. For a block of length $L$, let $v$ be a shifted copy of the pattern inside the block and zero outside. The contributions from the ends are bounded, and the variance of the relative phase satisfies
\begin{equation}\label{eq:blockloss}
 s^2\norm{B_a v}_2^2+\tau^2\norm v_2^2
 \le C_0+C_1 L(\epsilon^2+\delta^2+\tau^2).
\end{equation}
The squared visibility is the exponential of minus the left-hand side.

For a block that starts at site $u+1$, first compare the pattern with $\cos(k_0 j+ku+\varphi)$ at the relative sites $1\le j\le L$. At $\epsilon=0$, the pattern and its copy shifted by one site are linearly independent sinusoids. Their two projections over a period form an invertible linear map on the sine and cosine coefficients of the trial wave. By continuity, at least one of them responds to the signal at a rate of magnitude $\ge cL$ for all sufficiently small $|\epsilon|$ and sufficiently large $L$, uniformly in the initial phase. Incomplete periods change this rate by $O(1)$. The true wave number of the signal changes it by at most $|\kappa|L(L+1)/2$.

Take $L=\min(n,\lfloor c_*/b\rfloor)$ with a small fixed $c_*>0$, and $L=n$ if $b=0$. A suitable shifted copy then responds to the signal at a rate of order $L$ and has a visibility bounded away from zero. Leave two sites in fixed eigenstates between successive blocks, so that no source reaches two blocks. The $\lfloor(n+2)/(L+2)\rfloor$ independent measurements of the blocks give the information $\Omega(nL)$. For bounded short lengths, use the lower bound for product states in Eq.~\eqref{eq:baseline}, with the additional noise included. This proves the lower bound uniformly.

\subsection{Bounds from independent noise, detuning and level error}\label{app:gap}
The span of the signal operator bounds $\F$ by $n^2$. If $\tau>0$, the signal can be simulated by shifting the mean values of the independent phases of the sites to $\theta f_i$, which contain the Fisher information of at most $n/\tau^2$. A second classical simulation uses the sources of the original noise. Put $d_k=2\cos k-a$. If $d_k\ne0$, the source $j$ with the mean value $\theta\cos(kj+\varphi)/d_k$ for $0\le j\le n+1$ adds the required mean at every site. Thus
\begin{equation}\label{eq:mean}
 \F\le(n+2)/(s^2 d_k^2).
\end{equation}

For the level error, consider $|\delta|\le|\epsilon|/4$ and $\epsilon\ne0$. Write each level as $h_i=x_i+(\alpha+\epsilon)y_i$ with $(x_i,y_i)$ equal to $(0,0)$, $(1,0)$ or $(0,1)$, and use $(0,0)$ outside the array. The label of the source at $i$ has the exact form
\begin{align}
 \lambda_i&=h_{i-1}-ah_i+h_{i+1}
      =U_i+\alpha V_i+\epsilon d_i-\delta h_i,\label{eq:coarse}\\
 U_i&=x_{i-1}+x_{i+1}-y_i,\nonumber\\
 V_i&=y_{i-1}+y_{i+1}-x_i+y_i,\nonumber\\
 d_i&=V_i+x_i-(1+\alpha)y_i .\nonumber
\end{align}
Because $\alpha$ is irrational, the center $c_i=U_i+\alpha V_i$ identifies the pair of integers $(U_i,V_i)$. At this center, the three levels have $d_i\in\{V_i,V_i+1,V_i-1-\alpha\}$. The slopes $d_i-(\delta/\epsilon)h_i$ therefore remain uniformly separated for different levels. Configurations with the same level and the same center have identical labels and target values.

Apply Eq.~\eqref{eq:cluster} with $t=\epsilon$ and $r=3$ to the environment factor of the source at site $i$ with its full variance. It gives an observable $X_i$ with the mean $h_i$ and a variance of order $\epsilon^{-2}$ for each configuration. For a given configuration the factors are independent, so that the centered cross terms for $X=\sum_i f_i X_i$ vanish. Equation~\eqref{eq:gauge} gives
\begin{equation}\label{eq:gap}
 \F\le C n/\epsilon^2\qquad (0<|\epsilon|,\ |\delta|\le|\epsilon|/4)
\end{equation}
for every wave number of the signal considered here.

\subsection{A bound from the shift of the signal}\label{app:drift}
We now prove $\F\le Cn/|\kappa|$ for $0<|\kappa|\ll1$, uniformly in both signed errors. The main observation is that the environment can estimate how the level changes between sites that are one period apart, even if it cannot reliably distinguish the individual levels. The estimates stay within a bounded range, no matter how far apart two sites are. We use them as follows. A summation by parts writes the signal eigenvalue in terms of the changes of the levels along each residue class of sites modulo five, up to a term from the end. Every residue class is divided into stretches of about $1/|\kappa|$ sites. On each stretch, the environment gives an estimate of the part that depends on these changes with an error of the order of $1/|\kappa|$. The errors of the roughly $n|\kappa|$ stretches are independent, so that their squares add up to a mean squared error of the order of $n/|\kappa|$.

\paragraph*{Changes that are read independently.}
Let $h_i^0=x_i+\alpha y_i$ denote the ideal level. Split the environment of each source into $P=5$ independent copies with the variance $s^2/P$, which preserves the product of the overlaps. The label $\lambda_i$ in Eq.~\eqref{eq:coarse} lies near $c_i=(B_\alpha h^0)_i$, and different centers remain separated for small deviations. The first construction in \apref{app:cluster} returns $c_i$ with the same probability $p_c>0$ on every copy, also where labels within a group coincide.

With $u_j=\sin(jk_0)/\sin k_0$, the repeated use of $h^0_{t+1}=\alpha h_t^0-h^0_{t-1}+c_t$ gives
\begin{equation}\label{eq:increment}
 h^0_{i+P}-h^0_i=\sum_{t=i+1}^{i+P-1}u_{i+P-t}c_t ,
\end{equation}
because the solution without centers repeats after $P$ steps, and $u_j$ is the response to a single center of size one. Use one copy for each residue class of sites modulo $P$. Keep a change of the level when all $P-1$ centers that it needs have been read. For a fixed residue class, the intervals in Eq.~\eqref{eq:increment} do not overlap, and different classes use different copies. For any configuration, each change is therefore revealed independently with the probability $p=p_c^{P-1}>0$ and otherwise remains unknown.

\begin{lemma}[Difference between two ends]\label{lem:binary}
Let $x_0,\ldots,x_m\in\{0,1\}$ be a binary sequence of which each change is revealed independently with the probability $p>0$. There is an unbiased estimator of $x_m-x_0$ whose magnitude is at most $(2-p)/p$ for every sequence and length.
\end{lemma}
\begin{proof}
Let $N'$ be the number of revealed nonzero changes and let $d_f$ and $d_l$ be the signs of the first and the last of them, both zero if none is revealed. With $q'=1-p$, take
\begin{equation}\label{eq:binary}
 Z=\frac{2-p}{2p}(d_f+d_l)-\frac{q'}{p}\ind_{\{N'=1\}}d_f.
\end{equation}
If the sequence has $J\ge1$ nonzero changes, their signs alternate, starting with some $d\in\{-1,1\}$. The expectation values are
\begin{align*}
 \E d_f&=\frac{dp}{2-p}\big(1-(-q')^J\big),\\
 \E d_l&=(-1)^{J-1}\E d_f,\\
 \E[\ind_{\{N'=1\}}d_f]&=p(q')^{J-1}d\sum_{j=0}^{J-1}(-1)^j .
\end{align*}
For even $J$ the expectation value of $Z$ is zero. For odd $J$ the two terms give $d(1+(q')^J)-d(q')^J=d$. The cases $J=0$ and $p=1$ are immediate. For a single revealed sign $Z=d_f/p$, and otherwise the first term alone gives the stated bound.
\end{proof}

The three positive ideal gaps $1$, $\alpha$ and $1-\alpha$ are distinct. Each revealed nonzero change with its sign therefore identifies both ideal levels in their order, and a change of zero means that no level changes. For each ideal level $r$, apply Lemma~\ref{lem:binary} to the binary sequence $\ind_{\{h_i^0=r\}}$ along one residue class. Multiply its estimate by the actual level of type $r$ and sum over $r$. For any two sites in this class, the result is an unbiased estimate of $h_i-h_j$ with a magnitude of at most $3(2-p)/p$ that uses only the changes between these sites. The three estimates need not be independent.

\paragraph*{Summing along a residue class.}
For one residue class, denote the actual levels by $x_j=h_{r+jP}$ and the values of the signal by $a_j=f_{r+jP}$, where $0\le j<m$ and $1\le r\le P$. Put $S_j=\sum_{t=0}^j a_t$ and $M=\lceil1/|\kappa|\rceil$. Since $Pk_0=2\pi$, a geometric sum gives $|S_j|\le2/|1-e^{\ii P\kappa}|\le C M$. Summation by parts yields
\begin{equation}\label{eq:parts}
\begin{split}
 \sum_{j=0}^{m-1}a_jx_j={}&S_{m-1}x_{m-1}\\
                  &+\sum_{j=0}^{m-2}S_j(x_j-x_{j+1}).
\end{split}
\end{equation}
Divide the indices of the changes into consecutive intervals $[u,v)$ of length at most $M$, all of full length except for the last one. Within an interval,
\begin{equation}\label{eq:chunks}
\begin{split}
 \sum_{j=u}^{v-1}S_j(x_j-x_{j+1})
   ={}&S_u(x_u-x_v)\\
   &+\sum_{j=u+1}^{v-1}a_j(x_j-x_v).
\end{split}
\end{equation}
Replace each difference on the right-hand side by its bounded unbiased estimate. The estimate of the whole interval has a magnitude of order $M$, because the sum of the absolute coefficients is at most $|S_u|+M$. Errors within an interval may be correlated. Errors of different intervals have zero mean and are independent for a given configuration, because they use different changes, even if two intervals share an end.

Set the estimate of the first term in Eq.~\eqref{eq:parts} to zero. Its error is $O(M)$ in each of the fixed number of classes. In total, there are $O(n/M+1)$ intervals, so that the conditional mean squared error for $g_h$ is at most $C(nM+M^2)$, uniformly in $h$. Use Eq.~\eqref{eq:estim} for $n\ge M$ and the bound from the span for $n<M$. This gives
\begin{equation}\label{eq:drift}
 \F=O\big(n\min\{n,|\kappa|^{-1}\}\big).
\end{equation}
The first term in Eq.~\eqref{eq:parts} shows why the proof does not need an estimate of an absolute level where labels nearly coincide.

\subsection{Combination of the bounds, and qubits}
If $\delta\ne0$ and $|\kappa|\le|\delta|/4$, then $|d_k|\ge|\delta|-2|\kappa|\ge|\delta|/2$ in Eq.~\eqref{eq:mean}. If $|\kappa|>|\delta|/4$, the bound from the shift of the signal gives $O(n/|\delta|)$, which implies $O(n/\delta^2)$ for small $|\delta|$. This covers the detuning for all small deviations. If $\epsilon\ne0$ and $|\delta|>|\epsilon|/4$, it also implies $O(n/\epsilon^2)$. Otherwise Eq.~\eqref{eq:gap} applies for nonzero $\epsilon$. Together with the bounds from the span and from the independent noise, these estimates prove the upper half of Theorem~\ref{thm:robust}, because the largest of the four terms in $b$ is at least $b/4$.

The same proof covers the three cases $a_0=-1$, $0$ and $1$ in which a qubit with the levels $0$ and $1$ is protected. Use the corresponding pattern in Eq.~\eqref{eq:resword}, $k_0=\arccos(a_0/2)$, $a=a_0+\delta$ and $P=3$, $4$ or $6$, respectively. Each group then has at most two labels, the changes are already binary, and $Pk_0$ is an integer multiple of $2\pi$. Equations~\eqref{eq:blockloss}, \eqref{eq:mean} and \eqref{eq:drift} give Eq.~\eqref{eq:robust} with $\epsilon=0$. More generally, for any protected pattern of Theorem~\ref{thm:general}, additional independent noise of variance $\tau^2$ alone gives $\Theta(n\min\{n,\tau^{-2}\})$. For the lower bound, use shifted copies of the pattern on blocks of a length comparable to $\min\{n,\tau^{-2}\}$ that are separated by $q$ sites, and for the upper bound the simulation with independent phases.
\section{Estimation with a fixed total cost}\label{app:risk}
This appendix proves Theorem~\ref{thm:risk}. It first shows that no strategy can have a smaller error, then analyzes the strategy in Fig.~\ref{fig:ladder}, and finally treats a fixed number of shots with arrays of one length.

\subsection{Lower bound for adaptive strategies}
Write $L_*=\min\{N,b^{-1}\}$. For given earlier outcomes, the next shot with an array of length $\ell$ has a Fisher information of at most $C\ell\min\{\ell,b^{-1}\}$ by Theorem~\ref{thm:robust}, where short arrays use the bound from the span. The score, which is the derivative of the logarithm of the likelihood, is a sum of conditional scores. Each of them has zero conditional mean, so that the cross terms vanish. If a strategy stops early, fill it up with outcomes that contain no information. The fixed total cost therefore bounds the Fisher information of all outcomes together by $CNL_*$, even if lengths and input states are chosen adaptively.

Take a smooth prior density $\pi_0$ inside the interval with finite $I_0=\int(\pi_0')^2/\pi_0\,\dd\theta$, for example a rescaled squared cosine that vanishes at the ends. The van Trees inequality \cite{gill} then gives an average squared error of at least $(CNL_*+I_0)^{-1}$. It follows if the estimation error is integrated against the derivative of the joint density and the Cauchy--Schwarz inequality is applied. The largest error is at least as large as the average error, which gives the lower bound. The estimator does not have to be unbiased.

\subsection{Doubling the length without losing the fringe}\label{app:unwrap}
Choose a shifted copy and a sign of $w^\epsilon$ for which the phase changes at the rate $g_{\rm per}>0$ per period if the signal is not shifted. A choice that works at $\epsilon=0$ has a $g_{\rm per}$ that is bounded from above and away from zero for all small $\epsilon$. Repeat it on the lengths $\ell_j=5\cdot2^j$, starting at site 1, and denote the actual rate by $g_j$. Without a shift of the signal, $g_j=2^j g_{\rm per}$. With a shift, the absolute change is at most $|\kappa|\ell_j(\ell_j+1)/2$. For a sufficiently small fixed $c_*>0$ and $\ell_j b\le c_*$, we therefore have
\begin{equation}\label{eq:ratio}
\begin{gathered}
 0.9\,2^j g_{\rm per}\le g_j\le1.1\,2^j g_{\rm per},\\
 \frac32<\frac{g_j}{g_{j-1}}<\frac52\quad(j\ge1).
\end{gathered}
\end{equation}
The visibility $V_j$ stays above a fixed $V_*>0$ by Eq.~\eqref{eq:blockloss}. Choose $\theta_0>0$ so small that $g_0\theta_0\le\pi/4$ for all allowed deviations.

For each $j=0,\ldots,J$ take $r_j$ independent outcomes in each of the two quadratures. Their mean values form the vector $V_j(\cos(g_j\theta),\sin(g_j\theta))$. Let $\widehat\phi_j$ be the angle of the vector of sample means, with any fixed convention at zero, and let $e_j\in[-\pi,\pi]$ be its error modulo $2\pi$. Hoeffding's inequality for each component gives constants $C,c>0$ such that
\begin{equation}
 \Pr(|e_j|>\pi/8)\le C e^{-cr_j},\qquad \E e_j^2\le C/r_j .
\end{equation}
Indeed, the angle is a Lipschitz function of the displacement if the error of the vector is below $V_*/2$. In the opposite case, which is exponentially unlikely, its squared error is bounded by $\pi^2$.

For the shortest array, divide the angle in $(-\pi,\pi]$ by $g_0$. For each longer array, select the member of $(\widehat\phi_j+2\pi\Z)/g_j$ that is closest to the previous estimate. If all errors so far are at most $\pi/8$, this is the correct fringe, since $(1+5/2)\pi/8<\pi$ by Eq.~\eqref{eq:ratio}. If the first failure occurs at $j$, the estimate moves by at most $\pi/g_j$. Every later change at the step $l$ is bounded by $\pi/g_l$. The geometric sum and the previous good estimate give a final squared error of at most $C/g_j^2$, also at $j=0$ because the interval is bounded. If all steps are successful, use the mean squared error of the last angle. Restricting the estimate to the interval cannot increase the error. The resulting upper bound is
\begin{equation}\label{eq:riskseries}
 C\left(\sum_{j=0}^{J-1}4^{-j}e^{-cr_j}
       +4^{-J}(r_J^{-1}+e^{-cr_J})\right).
\end{equation}

Choose the largest $J$ with $\ell_J\le\eta L_*$ for a sufficiently small fixed $\eta\le c_*$ and put $R=N/\ell_J$. Take
\begin{equation}
\begin{gathered}
 r_j=\lceil K(J-j+1+\log R)\rceil\quad(j<J),\\
 r_J=\lfloor R/4\rfloor ,
\end{gathered}
\end{equation}
where $cK>\log4+1$. By a geometric sum, all arrays except the longest cost at most $C_K\ell_J(1+\log R)$. Since $R\ge1/\eta$, a smaller $\eta$ makes this cost at most $N/2$, which leaves enough for both final quadratures. The sum in Eq.~\eqref{eq:riskseries} is $O(4^{-J}/R)$, and so are the final terms. Since $\ell_J$ agrees with $L_*$ up to constant factors, the error is $O(1/(NL_*))$. If no such $J$ exists, $L_*$ is bounded. Repeating the first measurement on five sites is then sufficient for an error of $O(1/N)$ on the fixed interval, and the estimate zero covers bounded total costs. This proves Theorem~\ref{thm:risk}.

\subsection{A fixed number of shots with one length}\label{app:fixed}
A different way to count fixes $n$ and limits the number of new shots to $\nu$. Under the assumptions of Theorem~\ref{thm:general}, consider $|\theta|\le c_0/n$ with a sufficiently small fixed $c_0>0$. The smallest possible worst-case error without a quantum memory between the shots is
\begin{equation}\label{eq:fixed}
 \cR_{\nu,n}=
 \begin{cases}
 \Theta((\nu n^2)^{-1})&\text{protected},\\
 \Theta(\min\{n^{-2},(\nu n)^{-1}\})&\text{otherwise},
 \end{cases}
\end{equation}
where ``protected'' means that a protected pattern exists. A prior that is scaled to this interval has the Fisher information $O(n^2)$, and the argument of the lower bound above gives $\Omega(1/(\nu\F+n^2))$. In the linear case, one may even allow a quantum memory between complete shots. If all $\nu$ independent classical samples from Eq.~\eqref{eq:cs} are supplied, they simulate every such strategy with the total information $O(\nu n)$.

In the quadratic case, a shifted cat state responds to the signal at a rate of order $n$ with a visibility that is bounded from below. On the given interval, the derivative of its sine quadrature has a magnitude of at least $c n$ after a choice of the sign. Restrict the sample mean to the image of the interval and invert it to obtain the error $O(1/(\nu n^2))$. In the linear case, use the product state from Eq.~\eqref{eq:baseline}. With the selected sites $I$, the outcomes $Y_i\in\{-1,1\}$ and $S_I=\sum_{i\in I}f_i^2$, the sum $\sum_{i\in I}f_iY_i$ has a variance of at most $S_I$ and a mean whose derivative is at least $e^{-\sigma^2\Delta^2/2}\Delta S_I/2$ for $|\theta|\le\pi/(3\Delta)$. The restricted inversion gives the error $O(1/(\nu n))$. The better of this procedure and of the estimate zero proves Eq.~\eqref{eq:fixed}. On a sufficiently small fixed interval, the error in the linear case is $\Theta(1/(\nu n))$ by the same proof with a fixed prior.
\section{A fixed signal and an unknown middle level}\label{app:calib}
This appendix asks what changes if the deviations are not known. If $\epsilon$ is known and $\delta^2+\tau^2\le B_0$ with a known small bound, use $b=\epsilon^2+B_0$ to set the lengths in \apref{app:unwrap}. The measurements of the phase only require a lower bound on the visibility. The worst-case error of this procedure over all deviations within this bound is optimal up to a constant factor, because a fixed known point on its boundary already gives the lower bound of Theorem~\ref{thm:risk}.

An unknown middle level changes the rate at which the phase responds to the amplitude. Write any ideal protected pattern of period five as $v_j^0=u_j+\alpha y_j$ with integers $u_j,y_j$, and its perturbed version as $v_j=u_j+(\alpha+\epsilon)y_j$. A comparison of the rational parts of the rule for noise-free patterns gives $u_{j-1}+u_{j+1}=y_j$. A sum over one period with the fixed signal gives $\sum f_j y_j=\alpha\sum f_j u_j$. Since $\alpha/(1+\alpha^2)=1/\sqrt5$,
\begin{equation}\label{eq:calphase}
 \sum_{j=1}^5 f_j v_j=(1+\epsilon/\sqrt5)\sum_{j=1}^5 f_j v_j^0 .
\end{equation}
The phases of all complete repetitions of these patterns therefore determine the same combination $\psi=\theta(1+\epsilon/\sqrt5)$. Other states or the visibilities may contain independent information.

\paragraph*{A calibration with a given cost.}
Suppose that $|\epsilon|\le W$ and $\delta^2+\tau^2\le B_0$ with small fixed bounds. Use $N_s\ge1$ exposed sensors for the sensing and $K\ge0$ for an independent calibration, with $N_s+K\le N$. On a sufficiently short fixed interval, the error is bounded uniformly by
\begin{equation}\label{eq:cal}
\begin{split}
 \sup\E[(\widehat\theta-\theta)^2]\le
 C\bigg(&\frac{1}{N_s\min\{N_s,(W^2+B_0)^{-1}\}}\\
        &+\theta_0^2\min\{W^2,K^{-1}\}\bigg),
\end{split}
\end{equation}
where the supremum is over the interval and both bounds. To prove this, use Eq.~\eqref{eq:calphase} with the ideal rates to estimate $\psi$ by doubling the length of the array. The lower bound on the visibility with $b=W^2+B_0$ gives the first term, where the fixed interval is reduced once to include the possible values of $\psi$.

For the calibration, use superpositions on single sites with the gaps $1$ and $h=\alpha+\epsilon$, and measure both quadratures for each gap. The lengths of the vectors of mean values are
\begin{equation}
\begin{gathered}
 V_1=e^{-(\sigma^2+\tau^2)/2},\qquad V_h=e^{-(\sigma^2+\tau^2)h^2/2},\\
 h=\sqrt{\log V_h/\log V_1}.
\end{gathered}
\end{equation}
The signal changes only their angles. Divide $K$ approximately equally among the four settings. The Euclidean norm is a Lipschitz function, so that the norms of the sample means estimate the two lengths with squared errors of $O(1/K)$. Restrict them to a compact subinterval of $(0,1)$ that contains the true visibilities. There, the inverse function above is Lipschitz for fixed $\sigma>0$, also uniformly over compact positive ranges of $\sigma$. Restrict the estimate of the gap to its bounds, or take $\widehat\epsilon=0$ if $W^2$ is smaller or $K<4$. Finally, divide $\widehat\psi$ by $1+\widehat\epsilon/\sqrt5$, which stays bounded away from zero, and restrict the result to the interval of amplitudes. The squared error is bounded by a constant times $(\widehat\psi-\psi)^2+\theta_0^2(\widehat\epsilon-\epsilon)^2$, which proves Eq.~\eqref{eq:cal}. The optimal joint estimation with an unknown gap remains open.
\section{Bounds for arrays of finite length}\label{app:finite}
This appendix explains how the numbers in Table~\ref{tab:reverse} were obtained and adds comparisons with qubits and for long arrays. Lower bounds come from explicit input states. Upper bounds hold for all inputs. For short arrays they follow from one linear system for the whole array, and for long arrays from a small linear system for each source. All comparisons use $a=\alpha$, $f_i=\cos(2\pi i/5)$, $s^2=\sigma^2/(2+\alpha^2)$, $\epsilon=\delta=\tau=0$ and levels with the span one.

\subsection{Input states for short arrays}
For $n=4$ and $\sigma=2$, use the state of uniform qutrits
\begin{equation}\label{eq:reverseprobe}
\begin{split}
 \ket{\psi_{\rm u}}=\frac{1}{\sqrt7}\Big(&\sqrt2\,\ket{0,0,0,0}+\sqrt3\,\ket{0,\tfrac12,\tfrac12,0}\\
       &+\sqrt2\,\ket{0,1,1,0}\Big).
\end{split}
\end{equation}
For the configurations $h=(0,x,x,0)$ in this state, $g_h=-(1+\alpha)x$. Equation~\eqref{eq:puregauge} for these three configurations with the weights $(2,3,2)$ gives $0.3830107<F(\psi_{\rm u})<0.3830108$. For the other rows of Table~\ref{tab:reverse}, take the cat state of golden qutrits with $v=(0,-d,-d,0)$ and $d=1-\alpha$. Its QFI is
\begin{equation}
 F_{\rm cat}=(1+\alpha)^2d^2\exp[-2s^2d^2(1+d^2)] .
\end{equation}
At $\sigma=6$, the two strict bounds in Table~\ref{tab:reverse} imply a ratio of more than ten.

Table~\ref{tab:qubit} compares golden qutrits with qubits. Each digit in the last column is an index, starting at zero, into the ordered list of gaps $(-1,-\alpha,-(1-\alpha),0,1-\alpha,\alpha,1)$. Each row therefore defines a pair of configurations of golden qutrits through the weights of the sites.

\begin{table}[b]
\caption{Short arrays of golden qutrits and qubits. The upper bounds hold for all inputs of qubits with the levels $\{0,1\}$. The lower bounds follow from Eq.~\eqref{eq:cat}. All inequalities are strict.}\label{tab:qubit}
\begin{ruledtabular}
\begin{tabular}{ccccc}
$n$ & $\sigma$ & Qubits, all inputs & Golden qutrits & Gaps\\
 & & (upper bound) & (cat state) & \\
\colrule
5&1   &2.793&2.945&\texttt{30056}\\
6&1   &3.379&3.588&\texttt{300464}\\
6&1.3 &1.800&2.113&\texttt{310365}\\
5&1.6 &0.638&1.149&\texttt{31145}\\
5&2.6 &0.01079&0.3527&\texttt{32244}\\
\end{tabular}
\end{ruledtabular}
\end{table}

\subsection{One matrix for each bound}\label{app:sylvester}
List all configurations in lexicographic order of increasing levels and number them by $i$, which in this subsection denotes a whole configuration. Let the columns of $E$ be the vectors $\ket{E_i}$, let $K=E^\dagger E$ be their real Gram matrix, and let $G_0=\diag(g_i)$ with $g_i=g_{h^{(i)}}$. Explicitly,
\begin{equation}\label{eq:fullgram}
 K_{ij}=\exp\!\left[-\frac{s^2}{2}\norm{B_\alpha(h^{(i)}-h^{(j)})}_2^2\right].
\end{equation}
This matrix is positive definite, because the map from configurations to labels is injective and the labels are distinct. For a real symmetric matrix $T$ define $X=ETE^\dagger$. The squared errors in Lemma~\ref{lem:gauge} are
\begin{equation}\label{eq:wordcost}
 c_i(T)=(KTKTK)_{ii}-2g_i(KTK)_{ii}+g_i^2 .
\end{equation}
Every choice of $T$ gives $\F\le4\max_i c_i(T)$. To specify a choice by a short list of positive integers $w_i$, put $W=\diag(\sqrt{w_i})$ and $A_w=WKW$ and solve
\begin{equation}\label{eq:sylvester}
 A_wY+YA_w=2G_0,\qquad T=WYW .
\end{equation}
The solution is real, symmetric and unique, because $A_w$ is positive. It minimizes $\sum_i w_i c_i(T)$. To see this, vary the weighted squared error with respect to $X$, which gives
\[
 (EW^2E^\dagger)X+X(EW^2E^\dagger)=2EW^2G_0E^\dagger .
\]
On the column span of $E$ this is equivalent to Eq.~\eqref{eq:sylvester}. Consequently, $4\sum_i w_ic_i(T)/\sum_iw_i$ is the QFI of the superposition whose probabilities are proportional to $w_i$. This gives the lower bound for Eq.~\eqref{eq:reverseprobe}, where only the configurations in this state are used. For an upper bound, keep \emph{every} configuration of the sensor and take the maximum, regardless of how $T$ was chosen.

\paragraph*{Checking the precision.}
For a symmetric approximate solution $\widetilde Y$ let $R=A_w\widetilde Y+\widetilde Y A_w-2G_0$. Diagonalizing $A_w$ gives
\begin{align}
 \norm{Y-\widetilde Y}_{\rm F}&\le\tfrac12\norm{A_w^{-1}}_\infty\norm R_{\rm F},\\
 \bigg|\sqrt{c_i(T)}-&\sqrt{c_i(W\widetilde YW)}\bigg|\nonumber\\
 &\le\underbrace{\tfrac12\Big(\sum_j w_j\Big)\norm{A_w^{-1}}_\infty\norm R_{\rm F}}_{\rho}.
 \label{eq:residual}
\end{align}
The subscripts denote the Frobenius norm and the maximum absolute row sum, respectively. The second inequality uses $\norm{EW}_{\rm op}^2\le\Tr A_w=\sum_j w_j$. The same bound holds for the square root of the weighted mean cost.

The numerical enclosures were obtained as follows. Start with $C=A_w$ and $\widetilde Y=G_0$. Update both matrices simultaneously to $(C+C^{-1})/2$ and $(\widetilde Y+C^{-1}\widetilde YC^{-1})/2$, respectively. After 36 steps, symmetrize $\widetilde Y$. Midpoints are sufficient in this iteration, since only the subsequent test of $R$ is used. Evaluating Eqs.~\eqref{eq:fullgram}--\eqref{eq:residual} again with outward enclosures at a precision of 320 bits gives $\rho<10^{-35}$ in every row, including the calculation with three configurations. For upper bounds we use the upper end of $4(\max_i\sqrt{c_i(W\widetilde YW)}+\rho)^2$. For Eq.~\eqref{eq:reverseprobe} we subtract $\rho$ from the positive weighted root mean square before squaring and multiplying by four. The values of $f$, in order from site 1, are $\alpha/2$, $-(1+\alpha)/2$, $-(1+\alpha)/2$, $\alpha/2$ and $1$, repeated. All listed noise strengths are exact decimals.

\paragraph*{Integer weights for Tables~\ref{tab:reverse} and \ref{tab:qubit}.}
Table~\ref{tab:weights} lists the weights in the order of the configurations in Eq.~\eqref{eq:fullgram}. For uniform qutrits and qubits, $w_i=w_{m+1-i}$ for $m$ configurations numbered from 1, and only the first $\lceil m/2\rceil$ entries are printed. The row of the golden qutrit gives all 81 entries.

\begin{table*}[t]
\caption{Integer weights that specify the upper bounds for short arrays.}\label{tab:weights}
\begin{ruledtabular}
\begin{tabular}{lccl}
Sensor & $n$ & $\sigma$ & Weights in lexicographic order\\
\colrule
Golden & 4 & 2 & \parbox[t]{0.76\textwidth}{\raggedright\footnotesize\ttfamily 75 182 102 9 70 170 1 3 2 9 13 1 144 340 148 6 64 34 1 1 1 6 6 1 146 318 77 182 573 412 13 103 338 1 1 1 70 103 2 340 1000 557 6 104 59 3 1 1 64 104 7 318 894 297 102 412 432 1 2 12 1 1 1 170 338 12 148 557 439 1 7 3 2 1 1 34 59 3 77 297 148\vspace{3pt}}\\
Uniform & 4 & 3.5 & \parbox[t]{0.76\textwidth}{\raggedright\footnotesize\ttfamily 1657 3380 2320 1179 3742 3792 65 735 1190 1179 1444 448 3151 5889 3597 1337 3987 3792 65 43 1 1337 1571 448 2484 4214 2320 3380 6377 4214 1444 4226 3987 43 481 735 3742 4226 1571 5889 10000\vspace{3pt}}\\
Uniform & 4 & 5 & \parbox[t]{0.76\textwidth}{\raggedright\footnotesize\ttfamily 23 41 27 17 45 42 1 11 14 17 21 8 37 64 41 18 46 42 1 1 1 18 22 8 26 44 27 41 67 44 21 51 46 1 8 11 45 51 22 64 100\vspace{3pt}}\\
Uniform & 4 & 6 & \parbox[t]{0.76\textwidth}{\raggedright\footnotesize\ttfamily 27 44 28 19 45 40 1 9 12 19 23 9 40 65 42 19 45 40 1 1 1 19 23 9 26 43 28 44 68 43 23 52 45 1 7 9 45 52 23 65 100\vspace{3pt}}\\
Qubit & 5 & 1 & \parbox[t]{0.76\textwidth}{\raggedright\footnotesize\ttfamily 1 738 1 1900 1 1 2 159 13 1 1 1 2000 1 717 1\vspace{3pt}}\\
Qubit & 6 & 1 & \parbox[t]{0.76\textwidth}{\raggedright\footnotesize\ttfamily 1 1 1117 7632 1 1 5160 8760 538 1 1 1 1044 1 1 1 1 1 1 6 1 1 1 6 10000 5074 1 1 7176 974 1 1\vspace{3pt}}\\
Qubit & 6 & 1.3 & \parbox[t]{0.76\textwidth}{\raggedright\footnotesize\ttfamily 3480 1754 15549 80925 1278 155 56330 93692 17617 2081 1 1 39126 3262 9870 7988 1708 1772 341 9377 1 1 204 3560 100000 56799 447 2313 81144 15180 3092 4400\vspace{3pt}}\\
Qubit & 5 & 1.6 & \parbox[t]{0.76\textwidth}{\raggedright\footnotesize\ttfamily 1270 2097 473 4948 781 1 1095 2289 678 338 1 260 5000 544 2231 1467\vspace{3pt}}\\
Qubit & 5 & 2.6 & \parbox[t]{0.76\textwidth}{\raggedright\footnotesize\ttfamily 66 52 30 100 35 4 34 67 30 15 1 17 96 29 54 69\vspace{3pt}}\\
\end{tabular}
\end{ruledtabular}
\end{table*}

\subsection{Bounds for long arrays}\label{app:large}
A local bound avoids the enumeration of $d^n$ configurations. For the evenly spaced levels $A_d=\{0,1/(d-1),\ldots,1\}$ with $d=2,3$, list the pairs $(u,r)$ in lexicographic order with $0\le u\le2(d-1)$ and $0\le r\le d-1$. The levels of the two neighbors add up to $u/(d-1)$, and the level in the center is $h_i=r/(d-1)$, where $i$ now denotes a pair. The distinct labels and their Gram matrix are
\begin{equation}
\begin{gathered}
 \lambda_i=(u-\alpha r)/(d-1),\\
 K_{ij}=\exp[-s^2(\lambda_i-\lambda_j)^2/2].
\end{gathered}
\end{equation}
The same list covers both ends, where a missing neighbor counts as zero. The labels are distinct because $\alpha$ is irrational. There are only six of them for $d=2$ and fifteen for $d=3$.

Write $E$ for the columns of the local environment. For a real symmetric matrix $M$ with the diagonal $h_i$, the operator $X=EK^{-1}MK^{-1}E^\dagger$ satisfies $E^\dagger X E=M$. Its mean for the label $i$ is exactly $h_i$, and its variance is $(MK^{-1}M)_{ii}-h_i^2$. If every variance is below $V$, the sum of independent local observables with the weights $f_j$ has exactly the desired mean $g_h$ for every configuration, and all cross terms of the centered error vanish. Lemma~\ref{lem:gauge} gives
\begin{equation}\label{eq:localbound}
 \F\le4V\norm f_2^2 .
\end{equation}
Because the mean is exact, no systematic error accumulates along the array.

To specify $M$, choose the weights in Table~\ref{tab:local}, keep the diagonal fixed and solve the linear equations
\begin{equation}\label{eq:msolve}
 w_i(MK^{-1})_{ij}+w_j(MK^{-1})_{ji}=0 \quad (i<j).
\end{equation}
These are the conditions for a minimum of $\sum_i w_i(MK^{-1}M)_{ii}$, a strictly convex quadratic function of the off-diagonal entries, so that the solution is unique. Interval arithmetic with a precision of 320 bits encloses $K^{-1}$, the solution of Eq.~\eqref{eq:msolve} and the diagonal of $MK^{-1}M$, and gives the strict bounds on the variance in the table. The largest linear system has 105 unknowns.

\begin{table}[t]
\caption{Local weights for Eq.~\eqref{eq:localbound}. The first half of the weights is printed, including the center if there is one, and the full list is symmetric about the center. The largest variance is rounded to five decimal places. The last column contains strict upper bounds.}\label{tab:local}
\begin{ruledtabular}
\begin{tabular}{cclcc}
$d$ & $\sigma$ & Weights & $\max_i\Var_i X$ & $V$\\
\colrule
2 & 1   & \parbox[t]{0.36\columnwidth}{\raggedright\ttfamily 687 2000 1643} &153.98155&154\\
2 & 1.6 & \parbox[t]{0.36\columnwidth}{\raggedright\ttfamily 137 200 184} &8.60789&8.61\\
2 & 2.6 & \parbox[t]{0.36\columnwidth}{\raggedright\ttfamily 419 151 500} &0.86197&0.862\\[2pt]
3 & 3   & \parbox[t]{0.36\columnwidth}{\raggedright\ttfamily 1 2 2 3 7 4 4 9} &117.82994&118\\
3 & 3.5 & \parbox[t]{0.36\columnwidth}{\raggedright\ttfamily 467 378 250 1000 713 221 342 566} &27.09187&27.1\\
3 & 4   & \parbox[t]{0.36\columnwidth}{\raggedright\ttfamily 109 185 83 296 451 176 212 500} &10.56885&10.58\\
3 & 5   & \parbox[t]{0.36\columnwidth}{\raggedright\ttfamily 66 126 14 178 397 126 174 500} &3.18944&3.19\\
3 & 6   & \parbox[t]{0.36\columnwidth}{\raggedright\ttfamily 148 122 1 309 383 154 294 500} &1.50779&1.51\\
\end{tabular}
\end{ruledtabular}
\end{table}

For $5\mid n$, $\norm f_2^2=n/2$. If $v_1,\ldots,v_5$ is one period of a protected pattern that starts at site 1, Eq.~\eqref{eq:edges} gives
\begin{equation}\label{eq:long}
 F_{\rm cat}=n^2\left(\frac{1}{5}\sum_{j=1}^5 f_jv_j\right)^2
 \exp[-2s^2(v_1^2+v_5^2)] .
\end{equation}
Equations~\eqref{eq:localbound} and \eqref{eq:long} together give Table~\ref{tab:large}. The lengths in this table demonstrate an advantage and are not necessarily the first ones at which it appears.

\begin{table}[t]
\caption{Long arrays with the notch at a signal with five sites per period. The upper bounds hold for all inputs of the sensor in the first column, the lower bounds for a cat state of golden qutrits. The first row uses $(0,-1,-\alpha,\alpha,1)$ in Eq.~\eqref{eq:long}, and the other rows use $(0,-\alpha,-(1-\alpha),1-\alpha,\alpha)$. All inequalities are strict.}\label{tab:large}
\begin{ruledtabular}
\begin{tabular}{lcccc}
Compared & $\sigma$ & $n$ & Its upper & Golden\\
sensor & & & bound & qutrits\\
\colrule
Qubit &1&4,000&1,232,000&1,727,459\\
Qubit &1.6&500&8,610&10,503\\
Qubit &2.6&200&344.8&436.97\\
Uniform qutrit &3.5&40,000&2,168,000&3,005,016\\
\end{tabular}
\end{ruledtabular}
\end{table}
\section{Many evenly spaced levels}\label{app:grid}
A sensor with many evenly spaced levels can approximate any weight. This appendix asks how many levels are needed if their number may grow with the array, which Theorem~\ref{thm:general} does not cover. Let $F_{n,M}^*$ be the largest QFI for the levels $A_M=\{0,1/M,\ldots,1\}$, where the integer $M\ge1$ may depend on $n$.

\subsection{Rounding a wave and approximating the golden pattern}
At any fixed notch $B(e^{\ii k})=0$ of finite order, there is a constant $c>0$ independent of $n$ and $M$ such that
\begin{equation}\label{eq:round}
 F_{n,M}^*\ge c n\min\{n,M^2\}
\end{equation}
for all $M\ge1$ and sufficiently large $n$. To see this, round $f_i$ on a block of length $L$ to the nearest point of $A_M-A_M$. The error is at most $1/(2M)$. The infinite wave of the signal leaves no remainders, so that the sum of the squared remainders inside the block is at most $L(\sum_r|b_r|)^2/(4M^2)$, and the ends add $O(1)$. The phase changes with $\theta$ at a rate of at least $\sum_{\rm block} f_i^2-L/(2M)$, which is $\Omega(L)$ uniformly in the starting site for $M\ge3$ and large $L$. Choose $L$ comparable to $\min\{n,M^2\}$ and separate successive blocks by $q$ unused sites. The information of the independent blocks adds up. Equation~\eqref{eq:baseline} covers small $M$ or $L$.

For $a=\alpha$ and $k=k_0$ a stronger bound holds,
\begin{equation}\label{eq:fibo}
 F_{n,M}^*\ge c' n\min\{n,M^4\}.
\end{equation}
Take successive positive Fibonacci numbers $p,Q$ with the largest $Q\le M$. The recurrence $u_{j+1}=u_j+u_{j-1}$ with $u_0=0$ and $u_1=1$ gives $Q\ge M/2$ and $|p/Q-\alpha|\le Q^{-2}$. The second bound follows, for example, from $u_{j-1}-\alpha u_j=(-\alpha)^j$ and $u_j\le\alpha^{-j}$. Use the repeating pattern
\begin{equation}
 v=(Q,p,-p,-Q,0)/M,\qquad e=(p-\alpha Q)/M.
\end{equation}
Its remainders are $(e,-(1+\alpha)e,(1+\alpha)e,-e,0)$ with $e=O(M^{-2})$. The amplitude $Q/M$ stays at least $1/2$. For large $M$, the pattern and its shifted copy have the same uniform response to the signal as in \apref{app:blocks}. The sum of the squared remainders is $O(L/M^4)$ inside a block and $O(1)$ at the ends. A length $L$ comparable to $\min\{n,M^4\}$ gives Eq.~\eqref{eq:fibo}, where product states again cover bounded small $M$. Both constructions obey the uniform bound $O(n^2)$ from the span.

\subsection{A matching bound for independent cat states}
At the notch with five sites per period, products of superpositions of two configurations on independent blocks attain at most $O(n\min\{n,M^4\})$. This includes a single block and mixtures of such states that carry a flag and do not depend on $\theta$.

For the weights $v_i=q_i/M$ of any block, with integers $|q_i|\le M$ that are zero outside the block, let $p_i=q_{i-1}+q_{i+1}$, so that $|p_i|\le2M$. If $q_i\ne0$, the conjugate $\alpha'=-(1+\alpha)$ gives
\begin{equation}
\begin{gathered}
 1\le |(p_i-\alpha q_i)(p_i-\alpha' q_i)|
   =|p_i^2+p_iq_i-q_i^2|,\\
 |(B_\alpha v)_i|\ge\frac{1}{(3+\alpha)M^2}.
\end{gathered}
\end{equation}
The integer product cannot vanish because both roots are irrational. If $T$ entries are nonzero, the sum of the squared remainders is at least $cT/M^4$, and the phase changes with $\theta$ at a rate of at most $T$. Even for unequal amplitudes, the QFI is therefore bounded by
\begin{equation}
 T^2\exp(-c'T/M^4)\le C T\min\{T,M^4\}.
\end{equation}
Additivity over independent blocks and convexity give the bound, which Eq.~\eqref{eq:fibo} matches. The proof controls individual coherences and leaves open which growth arbitrary superpositions can reach.
\section{Direct access to the phases and adjustable couplings}\label{app:oracle}
Somebody who could observe the field $\theta f_i+\beta_i$ at every site directly would obtain the same information for both sensors in Eq.~\eqref{eq:twoA}. We calculate it for the filter $1-az+z^2$ and a signal at its notch. At a fixed $|a|<2$ and $k=\arccos(a/2)$, the covariance of the phases on the open array is $\Sigma_n=s^2 B_a^\trans B_a$, where $B_a$ is the $(n+2)$-by-$n$ matrix of the remainders in Eq.~\eqref{eq:remainder}. The covariances of sites at the distances $0$, $1$ and $2$ are $\sigma^2$, $-2as^2$ and $s^2$, respectively, and all others vanish. With $g=B_av$, the recurrence and $g_0=v_1$ imply
\begin{equation}
 v_i=\sum_{j=0}^{i-1}\frac{\sin((i-j)k)}{\sin k}g_j .
\end{equation}
This proves that $B_a$ is injective, and $\norm v_2\le n\norm{B_av}_2/|\sin k|$ by the convolution inequality. Thus $\lambda_{\min}(\Sigma_n)\ge c n^{-2}$.

Conversely, let $w$ be a nonnegative smooth function that is bounded by one, supported inside $(0,1)$ and positive on a subinterval. Put $u_i=w(i/(n+1))f_i$. The sum of the squared cosines on that subinterval gives $\norm u_2^2=\Theta(n)$ and $u^\trans f=\Theta(n)$. Without the factor $w$, the wave leaves no remainders, and the first differences of this factor are $O(n^{-1})$, so that $u^\trans\Sigma_nu=O(n^{-1})$ including the ends. This proves $\lambda_{\min}(\Sigma_n)=\Theta(n^{-2})$. For direct observation of the real Gaussian vector $\theta f+\beta$, the Fisher information satisfies
\begin{equation}
 \frac{(u^\trans f)^2}{u^\trans\Sigma_nu}\le f^\trans\Sigma_n^{-1}f
 \le \frac{\norm f_2^2}{\lambda_{\min}(\Sigma_n)} .
\end{equation}
Both bounds are of the order $n^3$, whatever the levels of the sensor are. Moreover, $\Sigma_n-\gamma\qid$ is not positive semidefinite for any fixed $\gamma>0$ at large $n$. An independent part of fixed variance can therefore not be subtracted from the phases themselves. The construction in \apref{app:local} is possible only because the number of levels is finite.

If adjustable couplings give a qubit any effective weight $u_i\in[-1,1]$, the same weights $u_i$ make the phase respond to the signal at a rate of order $n$ with a visibility of $1-O(n^{-1})$. This yields quadratic growth for every such $a$. If the weights were realized by different exposure times of the sites, signal and noise would have to be rescaled together during a shot, which Eq.~\eqref{eq:port} does not include.
\section{Calculation of the figures}\label{app:figures}
For Fig.~\ref{fig:idea}(c), we divide the array into independent blocks that are separated by two unused sites, so that no source reaches two blocks. On every block we use the best cat state that the following search finds. For a block of given length and position, we use dynamic programming: for a fixed penalty $\mu$, the largest value of $\sum_if_iv_i-\mu\sum_jr_j^2$ is built up from site to site, where only the last two weights have to be remembered. We repeat this for 70 values of $\mu$ and keep the best pattern found. A second recursion over $n$ then selects the best division into blocks. The result, shown for $\sigma=2$, $\varphi=0$ and $n=5,10,\ldots,100$, is a lower bound to $\F$ for both sensors.

Figure~\ref{fig:noise}(c) shows $s^2\sum_jr_j^2$ for the patterns $(1,\alpha,-\alpha,-1,0)$ and $(1,\frac12,-\frac12,-1,0)$, repeated $n/5$ times. The levels in Fig.~\ref{fig:design} are those of Eq.~\eqref{eq:sensors}. Figure~\ref{fig:drift}(b) shows Eq.~\eqref{eq:cat} at multiples of five for the pattern in Eq.~\eqref{eq:pent} that starts with $w_1$ at site 1, with $\varphi=0$ and $\epsilon=\tau=0$. For Fig.~\ref{fig:drift}(c), the best initial phase of the signal is assumed and the constant loss at the two ends is left out. The QFI of a block of length $L$ is then, to leading order, proportional to $L^2[\sin(\kappa L/2)/(\kappa L/2)]^2\exp[-s^2\delta^2L\sum_jw_j^2/5]$, and the figure shows the length at which this expression divided by $L$ is largest. The curves in Fig.~\ref{fig:ladder} are $\frac12[1+0.935\cos(g_j(\theta'-\theta))]$ for the assumed amplitude $\theta'$, where $0.935$ is the visibility for $\sigma=0.4$ if the pattern starts with $w_0$, for every length. The rates are $g_j=2^jg_0$ with $g_0=2.63$ for five sites at the best initial phase of the signal.

\bibliography{references}
\end{document}